\PassOptionsToPackage{dvipsnames, table}{xcolor} 
\documentclass[conference]{IEEEtran}
\IEEEoverridecommandlockouts

\usepackage{cite}

\usepackage{amsmath,amssymb,amsfonts}
\usepackage{graphicx}
\makeatletter
\newcommand{\paperfigure}[2][]{\begingroup\let\input@path\Ginput@path\IfFileExists{#2}{\includegraphics[#1]{#2}}{\fbox{\parbox[c][2cm][c]{0.92\linewidth}{\centering\footnotesize\nolinkurl{#2}}}}\endgroup}
\makeatother
\usepackage{textcomp}
\usepackage{xcolor}
\usepackage{booktabs}
\usepackage{multirow}
\usepackage{url}
\usepackage[hidelinks]{hyperref}
\usepackage{microtype}
\usepackage{tikz}
\usepackage{fontawesome5}
\usetikzlibrary{positioning,shapes.geometric,arrows.meta,calc,fit}
\usepackage{tabularx} 
\usepackage{tcolorbox}
\usepackage{enumitem}
\usepackage{xcolor}     
\usepackage{array}     
\usepackage{booktabs}  
\usepackage{longtable}  
\usepackage{multirow}  
\usepackage{soul} 
\sethlcolor{red!8} 

\usepackage{array}
\usepackage{pgfplots}
\usepgfplotslibrary{groupplots}
\usetikzlibrary{patterns,patterns.meta}
\pgfplotsset{compat=1.18}

\pgfplotsset{
  rfig/.style={
    ybar, bar width=3.5pt,
    width=5.6cm, height=4.0cm,
    enlarge x limits=0.14,
    symbolic x coords={Bef,Sel,McA,ASR,OHN},
    xtick=data,
    xticklabel style={font=\scriptsize},
    yticklabel style={font=\scriptsize},
    ymajorgrids=true,
    grid style={dashed,gray!25},
    axis on top=false,
    tick align=outside,
  },
  s1/.style={fill=teal!80!blue, draw=teal!90!black},
  s2/.style={fill=orange!80, draw=orange!95!black},
  s3/.style={fill=teal!15, draw=teal!70, postaction={pattern=north east lines, pattern color=teal!65}},
  s4/.style={fill=orange!15, draw=orange!70, postaction={pattern=north west lines, pattern color=orange!65}},
  s5/.style={fill=gray!12, draw=gray!65, postaction={pattern=crosshatch dots, pattern color=gray!55}},
}

\newcommand{\eer}{EER}
\newcommand{\wer}{WER}
\newcommand{\uar}{UAR}
\newcommand{\noncomp}{\textcolor{red}{\textbf{*}}}

\title{The VoicePrivacy 2026 Challenge: Advancing Privacy and Utility in Multilingual Voice Anonymization}
\author{
\IEEEauthorblockN{Xiaoxiao Miao\textsuperscript{1}, Natalia Tomashenko\textsuperscript{2}, Xin Wang\textsuperscript{3}, Michele Panariello\textsuperscript{4}, Ridwan Arefeen\textsuperscript{5},\\
Sarina Meyer\textsuperscript{6}, Emmanuel Vincent\textsuperscript{2}, Nicholas Evans\textsuperscript{4}, Junichi Yamagishi\textsuperscript{3}, and Massimiliano Todisco\textsuperscript{4}}
\IEEEauthorblockA{\textsuperscript{1}Duke Kunshan University, China\\
\textsuperscript{2}Universit\'e de Lorraine, CNRS, Inria, LORIA, F-54000 Nancy, France\\
\textsuperscript{3}National Institute of Informatics, Tokyo, Japan\\
\textsuperscript{4}Audio Security and Privacy Group, EURECOM, France\\
\textsuperscript{5}Singapore Institute of Technology, Singapore\\
\textsuperscript{6}Institute for Natural Language Processing, University of Stuttgart, Germany}
}

\begin{document}              
\maketitle

\begin{abstract}
The 2026 edition of the VoicePrivacy Challenge evaluates voice anonymization while preserving linguistic content and emotion. The challenge comprises an English track and a new multilingual track covering English, French, German, and Spanish. We describe the tasks, evaluation protocol, baselines, and 23 systems submitted by 13 teams, and report the organizers' reproduced results under stronger, domain-aware speaker-verification attackers. Privacy and utility are evaluated through speaker verification, speech recognition, and speech emotion recognition. 
In both tracks, the submitted systems that cascade automatic speech recognition (ASR) and text-to-speech (TTS) modules achieve high privacy-protection performance in general, 
while their emotion-preservation performance varies substantially. 
A cross-language analysis of Track 2 demonstrated that English yields lower speaker-verification error rates than the others for most multilingual ASR+TTS systems, even though the result is confounded by differences in attacker training and evaluation data. 
A cross-emotion analysis showed that, for several submitted systems, the \emph{sad} emotion is the most challenging to preserve in the anonymized utterances.
Additional results also expose limitations of assessing privacy and emotion using separate corpora. These findings motivate future joint privacy-utility assessment with the same utterances and better-balanced attacker training resources across languages.
\end{abstract}


\section{Introduction}
\label{sec:intro}
Speech data fall within the scope of major privacy regulations, such as the European General Data Protection Regulation (GDPR)~\cite{Nautsch2019}. 
Speech signals encapsulate a wealth of personal information, including the speaker's identity, age, gender, health status, personality, racial or ethnic origin, geographical background, social identity, and socio-economic status. 
Formed in 2020, the VoicePrivacy initiative~\cite{tomashenko2020introducing, Tomashenko2021CSl} has spearheaded efforts to develop privacy-preserving solutions for speech technologies, focusing on \emph{voice anonymization}: the transformation of speech signals to conceal voice identity while preserving speech utility, e.g.\ linguistic content and emotion. 
The VoicePrivacy Challenge has progressively expanded its evaluation framework. 
The first edition, held in 2020, established a foundational evaluation framework for English voice anonymization~\cite{tomashenko2020introducing}. The second edition  extended it to assess prosody preservation~\cite{Tomashenko2021CSl,tomashenko2022voiceprivacy}, while the third edition introduced explicit requirements to preserve the speaker's emotional state~\cite{panariello2024voiceprivacy,tomashenko2026third}. 
Following the 2024 edition, the VoicePrivacy Attacker Challenge focused on developing stronger attacks against voice anonymization~\cite{tomashenko2026attacker_csl}.

The latest edition of the VoicePrivacy Challenge started in March 2026 and culminated in a workshop held jointly with the 6th Symposium on Security and Privacy in Speech Communication (SPSC),\footnote{\label{fn:spsc}\url{https://spsc-symposium.de/}} co-located with Interspeech 2026.\footnote{\url{https://interspeech2026.org/en-AU}}
Like previous editions, the 2026 edition introduced new directions and advances in voice anonymization. 
First, it introduced \emph{stronger, domain-aware attackers} optimized using domain-related data~\cite{arefeen2026dast}. At the time the challenge was designed, most state-of-the-art voice anonymization approaches were based on neural voice conversion (VC) methods.
The attacker was therefore pretrained using large-scale voice-converted speech data collected from the Source Speaker Tracing Challenge (SSTC)~\cite{li2024sstc} to learn characteristics relevant to voice anonymization, and subsequently fine-tuned using speech anonymized by each system under the semi-informed attack scenario.
Second, evaluation was extended for the first time to a \emph{multilingual} setting beyond English. 
The challenge was organized as two independent tracks:
\begin{itemize}[leftmargin=1.2em]
\item \textbf{Track~1: English anonymization}
following the setup of the previous edition of the challenge, with the objective of preserving linguistic content and emotional information while concealing the original speaker identity. 
Utility is assessed using the word error rate (\wer{}) of an automatic speech recognition (ASR) model and the unweighted average recall (\uar{}) of a speech emotion recognition (SER) model. 
The key differences from previous editions lie in the privacy evaluation: 
(1)~both cross-gender and same-gender trials are considered, 
while the attacker is assumed not to know 
the gender of the original speaker;
(2)~the attacker's automatic speaker verification (ASV) system is pretrained using large-scale voice-converted data and subsequently fine-tuned using anonymized English speech data.
\item \textbf{Track~2: Multilingual anonymization} of French, Spanish, English, and German speech data. 
Utility is measured using the \wer{} of a multilingual ASR model and the \uar{} of a multilingual SER model, while privacy is evaluated using ASV models pretrained on the same voice-converted data as Track~1 
and subsequently fine-tuned on
language-specific anonymized data.
\end{itemize}

This paper presents the following analyses and findings:
\begin{enumerate}
\item We present a systematic comparison and analysis of the 23 submitted systems, grouping them into ASR+text-to-speech (TTS), disentanglement-based VC, and generative VC systems. 
Among the submissions, ASR+TTS systems provide stronger privacy protection than VC systems for both tracks.

\item We assess privacy protection across languages
and emotion preservation across systems. For most  multilingual ASR+TTS systems, privacy protection in English is more challenging than in other languages. Performance of emotion preservation varies widely among ASR+TTS systems, with substantial degradation in preserving the \emph{sad} emotion for several systems across both tracks.

\item We discuss how attacker training resources, evaluation corpora, and attack coverage affect interpretation of privacy and utility results. We then identify priority directions for future editions of the VoicePrivacy Challenge.

\end{enumerate}

The remainder of this paper describes the challenge
design (Section~\ref{sec:design}), the privacy and utility evaluation
(Section~\ref{sec:eval}), the baseline systems
(Section~\ref{sec:baselines}), the submitted systems
(Section~\ref{sec:systems}),  the results and findings
(Section~\ref{sec:results}), 
future directions for improving the challenge and evaluation framework
(Section~\ref{sec:limitations}), and concluding
remarks (Section~\ref{sec:conclusion}).\footnote{Detailed system descriptions, numerical scores, and additional analyses will be included in an extended version of this paper on arXiv.} 
\section{Challenge design}
\label{sec:design}
We present an overview of the challenge setup: the anonymization task, the attack model, training resources, and development and evaluation datasets.

\subsection{Voice anonymization task}
\label{sec:task}
Privacy protection is formulated as a game between a \emph{defender} and an \emph{attacker}. The defender shares anonymized utterances for downstream ASR and SER tasks, while the attacker attempts to identify the speakers from their anonymized utterances.

In both tracks, the utterances shared by the defender are referred to as \emph{trial} utterances. To conceal the speaker's identity, the defender processes each utterance with a voice anonymization system before sharing. The resulting utterance should sound as if it were spoken by another speaker, referred to as a \emph{pseudo-speaker}. 
This may be an artificial voice that does not correspond to any real speaker.
Participants were tasked with developing a system for each track that satisfies the following requirements:
(a)~to output a speech waveform;
(b)~to conceal the speaker identity at the \emph{utterance level};
(c)~to preserve the linguistic content and emotional state.

The utterance-level requirement~(b) means that the system must assign the voice of a pseudo-speaker to each utterance independently of any other utterances. 
The pseudo-speaker assignment process must nonetheless be identical across all evaluation utterances and must not rely on the use of speaker labels.
Systems that assign a single pseudo-speaker to all utterances also satisfy this requirement. 

For Track~2, there is an additional requirement: 
(d)~to anonymize inputs in languages other than English as well. 

\begin{table*}[htp]
\caption{List of submitted teams. They are grouped into three system families: 
ASR + TTS cascades, disentanglement VC, 
and generative VC. More details are presented in Figure~\ref{fig:frameworks}.
The last column gives the number of submitted systems per track as ``track (\#systems)''. 
In total, 13 Track~1 and 10 Track~2 systems were submitted.
Because a challenge organizer is a member of the DKU team, T23\textsuperscript{\ensuremath{\dagger}} was evaluated \emph{hors concours} and excluded from the rankings.
Red asterisks mark noncompliant submissions.}
\centering
\footnotesize
\begin{tabular}{@{}llp{9.6cm}l@{}}
\toprule
\textbf{Team name (Ref.)} & \textbf{ID} & \textbf{Affiliations} & \textbf{Track (\#sys)} \\ \midrule
\multicolumn{4}{@{}l}{\itshape ASR + TTS cascades}\\ \midrule
Voicecode \cite{duan2026voxcpm} & T3 & Voicecode Technology Pte.\ Ltd. & 1 (1), 2 (1) \\
AISRC \cite{le2026aisrc} & T7 & Soongsil University, South Korea & 1 (1), 2 (1) \\
Radboud-Aalto (ZZZ) \cite{zheng2026radboud} & T15 & Radboud University, Netherlands; Aalto University, Finland & 1 (2), 2 (0) \\
RocknRiver \cite{bui2026rocknriver} & T18 & Japan Advanced Institute of Science and Technology (JAIST), Japan & 1 (1), 2 (2) \\
Caramelo \cite{ferreira2026caramelo} & T24 & Federal University of Goi\'as (UFG); Universidade Estadual de Campinas (Unicamp); Federal University of Mato Grosso (UFMT); S\~ao Paulo State University (Unesp), Brazil & 1 (1), 2 (1) \\
Chameleos \cite{xu2026chameleos} & T32\noncomp{} & ShanghaiTech University, China & 1 (1), 2 (0) \\
SHIVA \cite{benhsina2026shiva} & T37 & Orange Research, France & 1 (1), 2 (2) \\ \midrule
\multicolumn{4}{@{}l}{\itshape Disentanglement VC}\\ \midrule
Xihua-Voice-Processing \cite{zhang2026xihua} & T1 & Xihua University, China & 1 (1), 2 (0) \\
PSST1 \cite{nguyen2026psst1} & T2\noncomp{} & Aalto University, Finland; Ruhr Universit\"at Bochum, Germany; INESC-ID and Instituto Superior T\'ecnico, University of Lisbon, Portugal; Technische Universit\"at Berlin, Germany & 1 (1), 2 (0) \\
AI4AI \cite{han2026ai4ai} & T11 & Beijing University of Posts and Telecommunications, China & 1 (0), 2 (1) \\
M-PSIvacy \cite{schneider2026mpsi} & T12 & Grenoble Alpes University, CNRS, Grenoble INP, LIG and LJK, France & 1 (1), 2 (0) \\
SpeechTek \cite{sepanta2026fbk} & T13 & Fondazione Bruno Kessler (FBK), Trento, Italy & 1 (1), 2 (1) \\
\midrule
\multicolumn{4}{@{}l}{\itshape Generative VC}\\ \midrule

DKU \cite{shi2026dku} & T23\textsuperscript{\ensuremath{\dagger}}  & Duke Kunshan University, China; Xiaomi Corporation, China; The Chinese University of Hong Kong, Shenzhen, China & 1 (1), 2 (1) \\ \bottomrule
\multicolumn{3}{@{}l}{\textbf{Total: 13 teams (12 in Track~1, 8 in Track~2)}} & \textbf{1 (13), 2 (10)} \\ \bottomrule
\end{tabular}
\label{tab:teams}
\end{table*}

\subsection{Attack model}
\label{sec:attack}
For each speaker of interest, the attacker is assumed to have access to unprotected utterances spoken by that speaker. These are referred to as \emph{enrollment}
utterances. Using an ASV model, the attacker attempts to re-identify the speaker of each anonymized trial utterance. 
The attacker is assumed to have access to: 
(a)~several enrollment utterances per speaker; 
(b)~the voice anonymization system employed by the defender;
(c)~multiple training utterances, which can be anonymized using this system and used to train a stronger attacker ASV model. 

Using this information, the attacker anonymizes the enrollment utterances to reduce the mismatch with the trial utterances 
and trains an ASV model adapted to the anonymization system. 
Following the terminology of~\cite{Tomashenko2021CSl,tomashenko2026third}, we refer to this model as a
\textit{semi-informed} ASV attacker and to the equal error rate (\eer{}) computed using it as the
\textit{semi-informed} \eer{}.

For Track~1, the attacker's training list (c) is sampled from an English dataset; for Track~2, it is sampled from a multilingual dataset.
Instead of training an ASV model from scratch using anonymized data, the attacker uses an ASV model pretrained on large-scale voice-converted speech collected from the Source Speaker Tracing Challenge (SSTC)~\cite{SSTC2024EvalPlan}.
It is then further fine-tuned on anonymized training data for privacy assessment and ranking in both tracks.
This design follows a dual-stream voice anonymization attacker with staged training
(DAST)~\cite{arefeen2026dast}, for which ablations show that SSTC pretraining substantially lowers the semi-informed \eer{} relative to a model trained without anonymized data.
A comparison of Track~1 attackers with and without SSTC pretraining is reported in Appendix~\ref{app:sstc_pretraining}. Appendix~\ref{app:loss} examines the relationship between attacker training loss and test \eer{}.

\subsection{Datasets}
\label{sec:data}
Publicly available resources were used for training, development, and evaluation. 
Development and evaluation data were defined by the organizers, while training resources were defined collectively by participants who proposed specific datasets and pretrained models. 
To ensure a fair evaluation, participants were required to use only the datasets and models included in the list of permitted training resources provided in the evaluation plan~\cite{vpc2026evaluationplan}.

\textbf{Track~1} -- Development and evaluation datasets are identical to those
of the previous edition of the challenge. They comprise subsets of \textit{LibriSpeech}~\cite{panayotov2015librispeech}, with 40 trial speakers per partition, and \textit{IEMOCAP}~\cite{Busso08}.
Speaker verification trials include both same-gender and cross-gender pairs, collectively referred to as \emph{mixed} trials.
Privacy and content utility are evaluated using the \textit{LibriSpeech} subsets.
Emotion utility is evaluated using \textit{IEMOCAP}.

\textbf{Track~2} -- Development and evaluation
datasets are derived from \textit{MLS}~\cite{Pratap2020MLSAL}.
We select four high-resource languages from the \textit{MLS} development and evaluation sets: French (18 speakers), Spanish (20), English (42), and German (30).
Each language includes at least nine female and nine male speakers, and the original \textit{MLS} splits are preserved. 
Privacy and content utility are evaluated separately for each language, and the resulting scores are averaged without weighting across the four languages.
When the challenge was designed, no single suitable emotion dataset covering all four languages was available.
Emotion utility is therefore evaluated using a combined dataset, which we name \textit{EmoTrack2}, compiled from subsets of four existing emotion datasets, one for each target language:
\textit{Oreau} for French~\cite{kerkeni2020oreau}, \textit{MESD} for Spanish~\cite{duville2022mesd}, \textit{EMNS} for English~\cite{EMNS_corpus}, and
\textit{EmoDB} for German~\cite{burkhardt2005emodb}.
The resulting dataset contains four emotion categories (\emph{angry}, \emph{neutral}, \emph{happy}, and \emph{sad}), with 1{,}047 development utterances and 994 evaluation utterances.
The selected utterances are approximately balanced across emotion categories and languages.

Detailed development and evaluation dataset statistics
for both tracks are provided in Tables~2--4 of the evaluation
plan~\cite{vpc2026evaluationplan}.

\begin{figure*}[h]
  \centering
   \paperfigure[width=0.9\textwidth]{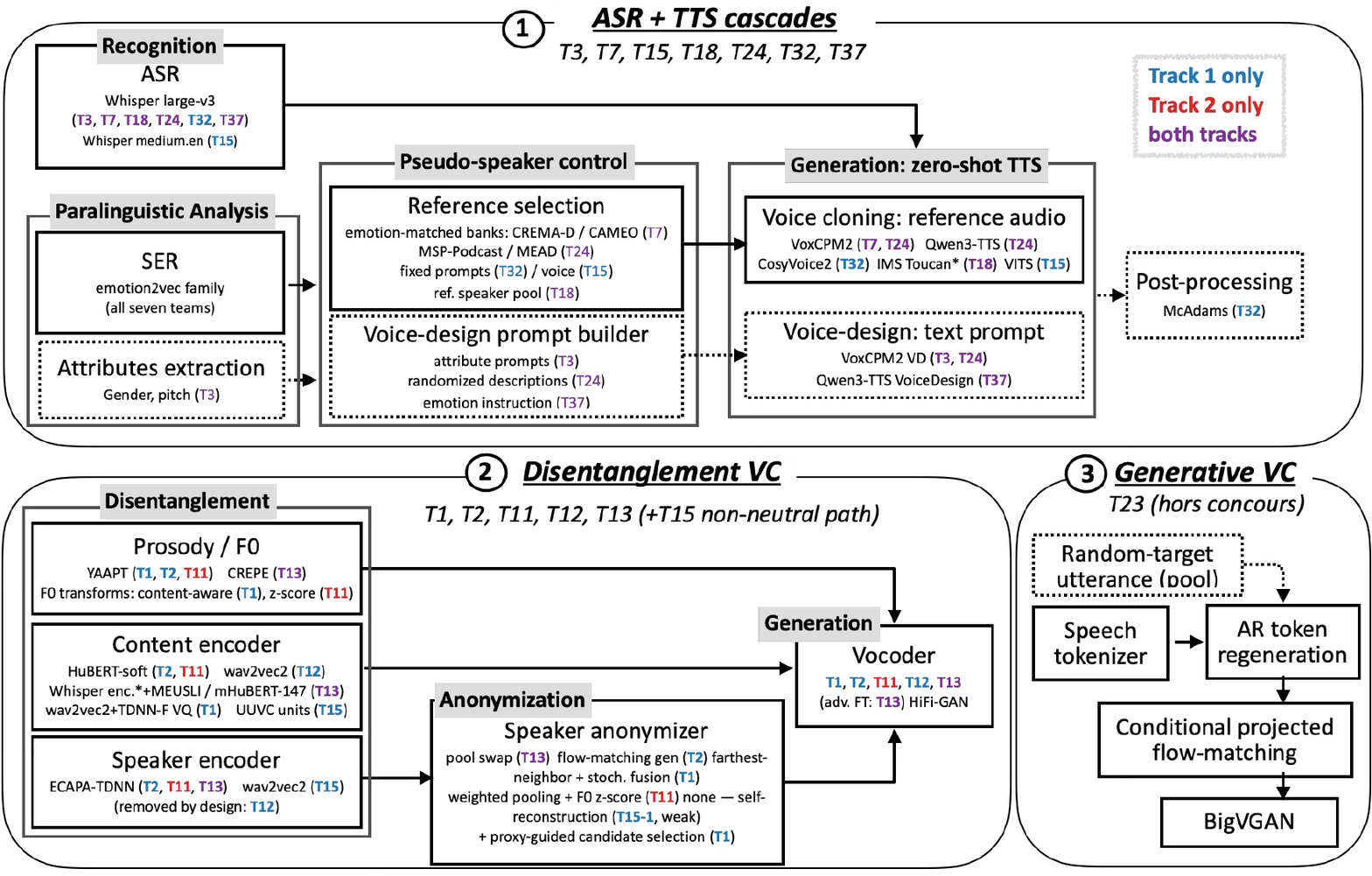}

  \caption{Architecture templates instantiated by the submitted systems:
  (1)~ASR + TTS cascades, (2)~Disentanglement VC, and (3)~Generative VC
  (T23\textsuperscript{\ensuremath{\dagger}} ). Each slot lists the alternative components chosen by the teams.  
  Team IDs are colored by track participation (blue: Track~1 only, red: Track~2 only, purple: both tracks), 
  dashed boxes indicate optional stages. Red asterisks mark noncompliant submissions.}
  \label{fig:frameworks}
\end{figure*}

\newcommand{\bubl}[3]{\tikz[baseline=-0.55ex]{\fill[#1] (0,0) circle ({0.85mm*sqrt(#2)});}\hspace{0.25em}{#3\,$\times$#2}}
\begin{table*}[!t]
\centering
\caption{Summary of the submitted Track~1 systems.
Colors in the first column highlight the privacy category of the
corresponding systems on the evaluation set (semi-informed EER):
\fcolorbox{black}{Orange!20}{\rule{0pt}{4pt}\rule{4pt}{0pt}} EER$\geq10\%$,
\fcolorbox{black}{Emerald!10}{\rule{0pt}{4pt}\rule{4pt}{0pt}} EER$\geq20\%$,
\fcolorbox{black}{Emerald!30}{\rule{0pt}{4pt}\rule{4pt}{0pt}} EER$\geq30\%$,
\fcolorbox{black}{Emerald!70}{\rule{0pt}{4pt}\rule{4pt}{0pt}} EER$\geq40\%$.
Grey cells \fcolorbox{black}{Gray!5}{\rule{0pt}{4pt}\rule{4pt}{0pt}} indicate systems with EER below 10\%, which do not
meet the minimum threshold for any privacy category.}
\label{tab:summary_track1}
\footnotesize
\setlength{\tabcolsep}{4pt}
\begin{tabular}{@{}l l p{4.6cm} p{5.2cm} p{4.8cm}@{}}
\toprule
\textbf{ID} & \textbf{Team} &
\textbf{Main components} & \textbf{Pseudo-speaker / anonymization strategy} &
\textbf{Emotion preservation} \\
\midrule
\multicolumn{5}{@{}l}{\textit{(1) ASR + TTS cascades}} \\
\cellcolor{Emerald!70}T3 & Voicecode &
Whisper large-v3 / \texttt{emotion2vec\_plus\_large} / VoxCPM2 voice-design &
Natural-language prompt from coarse attributes; gender flip; no source acoustics &
Emotion-to-style-descriptor mapping; ASR+SER candidate gating; slower-speaker-rate variants for \emph{sad} \\
\cellcolor{Emerald!30}T7 & AISRC &
Whisper large-v3 / \texttt{emotion2vec\_plus\_large} / VoxCPM2 Controllable Cloning &
Fixed 8-s emotion-matched reference per class (CREMA-D, SER-verified) &
Reference prompt + explicit emotional text instruction \\
\cellcolor{Emerald!30}T15-1 & ZZZ &
\texttt{emotion2vec\_base} gate; Whisper medium.en / VITS; UUVC &
Neutral: fixed VITS target; non-neutral: UUVC self-reconstruction &
Emotion-adaptive anonymization-strength switching \\
\cellcolor{Emerald!30}T15-2 & ZZZ &
\texttt{emotion2vec\_base} gate; Whisper medium.en / VITS &
Neutral: fixed VITS target; non-neutral: left unchanged &
As T15-1 \\
\cellcolor{Emerald!30}T18 & RocknRiver &
Whisper / emotion2vec / IMS Toucan + HiFi-GAN &
Single fixed reference embedding; fixed-F0/duration prosody normalization (neutral utterances only); multi-objective IMS Toucan fine-tuning (EmoDB, CREMA-D, RAVDESS, CosyVoice2 synthetic) &
Learnable emotion embedding; prototype-contrastive SER loss in fine-tuning \\
\cellcolor{Emerald!30}T24 & Caramelo &
Whisper large-v3 / emotion2vec / Qwen3-TTS 1.7B + VoxCPM2 &
Top-50 emotion-similarity retrieval from voice bank (MSP-Podcast, CAMEO, MEAD), randomized &
Per-emotion specialist ensemble routed by predicted emotion \\
\cellcolor{Emerald!30}T32\noncomp{} & Chameleos &
Whisper large-v3 / \texttt{emotion2vec\_plus\_large} / CosyVoice2 &
Fixed prompts from one IEMOCAP speaker; instruction-controlled synthesis for angry; mild McAdams post-processing &
Emotion-conditioned prompt selection (zero-shot / instruct paths) \\
\cellcolor{Emerald!30}T37 & SHIVA &
Whisper large-v3 / \texttt{emotion2vec\_base} / Qwen3-TTS VoiceDesign &
Instruction-only synthesis; no voice description, reference, or source acoustics &
Fixed emotion-instruction phrase per detected class \\
\addlinespace[2pt]
\rowcolor{Gray!10}
\multicolumn{5}{@{}p{17.8cm}@{}}{\textit{Component usage (8 systems)}\quad
\textbf{ASR:}
\bubl{ForestGreen}{6}{Whisper large-v3}\;
\bubl{ForestGreen}{2}{Whisper medium.en}\quad
\textbf{SER:}
\bubl{ForestGreen}{8}{emotion2vec}\quad
\textbf{TTS:}
\bubl{ForestGreen}{3}{VoxCPM2}\;
\bubl{ForestGreen}{2}{Qwen3-TTS}\;
\bubl{ForestGreen}{2}{VITS}\;
\bubl{ForestGreen}{1}{CosyVoice2}\;
\bubl{ForestGreen}{1}{IMS Toucan}\;
\bubl{ForestGreen}{1}{UUVC}\quad
\textbf{Control:}
\bubl{ForestGreen}{4}{reference audio}\;
\bubl{ForestGreen}{3}{voice-design / instruction prompt}\quad
(training-free $\times$7, fine-tuned $\times$1)} \\
\midrule
\multicolumn{5}{@{}l}{\textit{(2) Disentanglement VC}} \\
\cellcolor{Orange!20}T1 & Xihua &
Frozen B5: wav2vec2--TDNN-F VQ / 247-spk one-hot / YAAPT F0 + HiFi-GAN &
Farthest-neighbor fusion + stochastic perturbation; content-aware F0 mean reversion; mini-batch candidate selection (inference-time only, no retraining) &
F0/RMS emotion proxy in candidate scoring \\
\cellcolor{Gray!5}T2\noncomp{} & PSST1 &
SSL-SAS: HuBERT-soft / ECAPA x-vector / YAAPT F0 + HiFi-GAN &
Flow-matching speaker-embedding generator trained on train-clean-360 x-vectors (encode--interpolate--decode, $w{=}0.25$) &
CFM emotion conditioning (ineffective) + SVM emotion compensation \\
\cellcolor{Gray!5}T12 & M-PSIvacy &
Frozen wav2vec2 L9 / FVQ 65536$\times$16 / bi-GRU + HiFi-GAN &
No speaker embedding by design; content-embedding-matching objective only (retrained on LibriTTS 
train-clean-100+360) &
None explicit (UAR 43.2\% emerges from wav2vec2 features) \\
\cellcolor{Gray!5}T13 & SpeechTek &
Frozen Whisper large-v3-turbo + MEUSLI~\cite{meusli} / ECAPA / CREPE + emotion2vec + HiFi-GAN &
VoxCeleb1 pool swap; 30-epoch speaker-adversarial fine-tuning of the LibriSpeech-trained vocoder (vs.\ frozen ECAPA) &
emotion2vec embedding via dual AdaIN~\cite{adain}; durations kept \\
\addlinespace[2pt]
\rowcolor{Gray!10}
\multicolumn{5}{@{}p{17.8cm}@{}}{\textit{Component usage (4 systems)}\quad
\textbf{Content:}
\bubl{BurntOrange}{2}{wav2vec2}\;
\bubl{BurntOrange}{1}{HuBERT-soft}\;
\bubl{BurntOrange}{1}{Whisper enc.}\quad
\textbf{Speaker:}
\bubl{BurntOrange}{2}{ECAPA}\;
\bubl{BurntOrange}{1}{one-hot inv.}\quad
\textbf{F0:}
\bubl{BurntOrange}{2}{YAAPT}\;
\bubl{BurntOrange}{1}{CREPE}\quad
\textbf{Vocoder:}
\bubl{BurntOrange}{4}{HiFi-GAN}\quad
\textbf{Anonymization:}
\bubl{BurntOrange}{2}{pool/inventory}\;
\bubl{BurntOrange}{1}{generative sampling}\;
\bubl{BurntOrange}{1}{removal}} \\
\midrule
\multicolumn{5}{@{}l}{\textit{(3) Generative VC}} \\
\cellcolor{Orange!20}T23\textsuperscript{\ensuremath{\dagger}}  & DKU &
Seed-VC v2 speech tokenizer / AR model / CFM + BigVGAN v2 &
Random-target-conditioned token regeneration; source-conditioning-aware projected CFG (training-free, no parameter updates) &
None explicit (token-level content preservation) \\
\addlinespace[2pt]
\rowcolor{Gray!10}
\multicolumn{5}{@{}p{17.8cm}@{}}{\textit{Component usage (1 system)}\quad
\textbf{Backbone:}
\bubl{Violet}{1}{Seed-VC v2 (AR + CFM)}\quad
\textbf{Vocoder:}
\bubl{Violet}{1}{BigVGAN v2}\quad
(entirely inference-time, no parameter updates)} \\
\bottomrule
\end{tabular}
\end{table*}

\providecommand{\bubl}[3]{\tikz[baseline=-0.55ex]{\fill[#1] (0,0) circle ({0.85mm*sqrt(#2)});}\hspace{0.25em}{#3\,$\times$#2}}
\section{Privacy and utility evaluation}
\label{sec:eval}

Privacy is measured with the \eer{} of an ASV model. Utility is measured with the \wer{} and \uar{}, computed using ASR and SER models, respectively.

\subsection{Track~1: English anonymization}

The attacker ASV model uses an ECAPA-TDNN~\cite{desplanques2020ecapa} speaker verification system with WavLM Large~\cite{Chen2021WavLM}\footnote{\url{https://huggingface.co/microsoft/wavlm-large}} weighted features combined with filter-bank features via mid-level fusion before the attentive pooling layer~\cite{arefeen2026dast}. The WavLM front-end is initialized from a pretrained checkpoint trained on \textit{LibriLight}~\cite{librilight}, \textit{VoxPopuli}~\cite{wang-etal-2021-voxpopuli}, and \textit{GigaSpeech}~\cite{GigaSpeech2021}, and is jointly fine-tuned with ECAPA-TDNN using approximately 9k hours of voice-converted data collected from the Source Speaker Tracing Challenge (SSTC)~\cite{SSTC2024EvalPlan}. These data were generated by seven VC systems using \textit{LibriSpeech} as source-speaker data and \textit{VoxCeleb}~\cite{nagrani2017voxceleb} as target-speaker data. 
The resulting model is denoted $ASV_{\text{base}}$.

The $ASV_{\text{base}}$ is further fine-tuned using each anonymization system's anonymized \textit{LibriSpeech train-clean-360} data, yielding the semi-informed attacker model $ASV_{\text{en}}^{\text{anon}}$~\cite{Tomashenko2021CSl,tomashenko2026third}. This fine-tuned model is used for estimation of semi-informed \eer{} results. A higher \eer{} indicates greater privacy.
For speakers with multiple enrollment utterances, embeddings are extracted for each utterance and then averaged. 

Content preservation is evaluated with a wav2vec2-based~\cite{baevski2020wav2vec} ASR model, $ASR_{\text{en}}$, fine-tuned using \textit{LibriSpeech train-960}. 
Emotion preservation is evaluated with the \uar{} of a wav2vec2-based SER model $SER_{\text{en}}$ fine-tuned using \textit{IEMOCAP}, with estimates averaged over five cross-validation folds. 
The lower the \wer{} and the higher the \uar{}, the greater the utility.

\subsection{Track~2: Multilingual anonymization}
For Track~2, the \eer{} and \wer{} are computed separately for each language and then averaged without weighting over the four languages. Emotion predictions are pooled across all four languages in \textit{EmoTrack2}, and the \uar{} is computed as the unweighted mean recall over the four emotion classes. 
The same pretrained base attacker as in Track~1 is fine-tuned using language-specific anonymized \textit{MLS} training subsets (en: 3{,}930 speakers / 18{,}986 utterances; fr: 142 / 4{,}658; de: 176 / 6{,}915; es: 86 / 3{,}587), resulting in four language-specific semi-informed attacker models.
Content preservation is evaluated with Whisper large-v3,\footnote{\url{https://huggingface.co/openai/whisper-large-v3}}~\cite{radford2023robust} ($ASR_{\text{mls}}$) decoding with the ground-truth language label, while emotion preservation is evaluated using  \texttt{emotion2vec\_plus\_large}.\footnote{\url{https://huggingface.co/emotion2vec/emotion2vec_plus_large}}~\cite{ma2024emotion2vec} ($SER_{\text{mls}}$) on \textit{EmoTrack2}.

For both tracks, we compute the \eer{} on the original (unprotected) speech as a reference for comparison with the \eer{}s obtained after anonymization.
For this reference, neither enrollment nor trial utterances are anonymized, and both are scored using $ASV_{\text{base}}$.\footnote{The resulting \eer{} provides an unprotected-speech reference under $ASV_{\text{base}}$. It is not intended to represent the strongest possible attack on original speech.}

\subsection{Privacy--utility trade-off and ranking}
\label{sec:eval-rank}
As in the previous edition of the challenge, multiple evaluation conditions are defined by minimum target privacy requirements. 
In the 2026 edition,
four evaluation
conditions are considered, with minimum target semi-informed \eer{}s of 10\%, 20\%, 30\%, and 40\%. 
Submissions satisfying a given privacy requirement are ranked according to their utility, separately using the \wer{} and the \uar. 
For Track~2, we use the \eer{} and \wer{} averaged over the four languages.

\section{Baseline voice anonymization systems}
\label{sec:baselines}
Track~1 baselines (\textbf{B2}, \textbf{B3}, \textbf{B4}, and \textbf{B5}) are inherited from the 2024 edition~\cite{tomashenko2024voiceprivacy}. 
The legacy \textbf{B1} baseline was removed, as was the \textbf{B6} baseline which is similar to, but not better than \textbf{B5}.
\textbf{B2}~\cite{patino2020speaker} is a purely signal-processing approach based on McAdams coefficients~\cite{mcadams1984spectral}. 
\textbf{B3}~\cite{meyer2023anonymizing} is a TTS-based system that extracts speaker embeddings, phonetic transcriptions, F0, energy, and phone durations, replaces the original embedding with an artificial embedding generated by a Wasserstein GAN, randomly modifies F0 and energy per phone, and synthesizes anonymized speech with FastSpeech2~\cite{ren2020fastspeech} + HiFi-GAN~\cite{kong2020hifi}. 
\textbf{B4}~\cite{panariello_speaker_2023} is a neural audio codec (NAC) language-modeling system that uses HuBERT-based semantic tokens and EnCodec~\cite{defossez2023high} acoustic tokens to render the input content with the voice of a pseudo-speaker selected from a predefined pool. 

\textbf{B5}~\cite{champion2023} is an ASR--bottleneck (ASR-BN) system that uses a wav2vec2 + TDNN-F acoustic model with a vector-quantized bottleneck to extract linguistic features. These features are combined with F0 and a target-speaker one-hot vector and then passed to a HiFi-GAN vocoder for speech synthesis.

We introduced three multilingual baselines for Track~2. \textbf{BM1}~\cite{miao2022language} is a HuBERT-based system designed for language-independent anonymization. Compared with the legacy \textbf{B1}, it uses pretrained HuBERT instead of the English-oriented ASR content extractor.
\textbf{BM2} and \textbf{BM3}, both similar to~\cite{meyer2024multilingual}, are multilingual extensions of \textbf{B3}. They use pretrained Whisper~\cite{radford2023robust} for ASR and the IMS Toucan multilingual synthesizer~\cite{lux2024massive} for speech synthesis, while retaining ECAPA-TDNN speaker encoding and GAN-based speaker anonymization. 
Unlike \textbf{BM2}, \textbf{BM3} does not use a prosody extractor or feed the original F0, energy, and phone durations into the synthesizer, as these features may carry speaker-specific information. Instead, these prosodic features are estimated from the transcription.

Further details can be found in the evaluation plan~\cite{vpc2026evaluationplan} and in publicly available baseline recipe scripts.\footnote{\url{https://github.com/Voice-Privacy-Challenge/Voice-Privacy-Challenge-2026}}

\begin{table*}[!t]
\centering
\caption{Summary of the submitted Track~2 systems. Color coding (average
evaluation-set semi-informed EER over the four languages) and the
noncompliance marker follow Table~\ref{tab:summary_track1}.}
\label{tab:summary_track2}
\footnotesize
\setlength{\tabcolsep}{4pt}
\begin{tabular}{@{}l l p{4.6cm} p{5.2cm} p{4.8cm}@{}}
\toprule
\textbf{ID} & \textbf{Team} &
\textbf{Main components} & \textbf{Multilingual strategy} &
\textbf{Emotion preservation} \\
\midrule
\multicolumn{5}{@{}l}{\textit{(1) ASR + TTS cascades}} \\
\cellcolor{Emerald!30}T3 & Voicecode &
Whisper large-v3 / VoxCPM2 Voice Design &
Three language-aware prompt profiles + ASR-gated conservative fallback &
None explicit (coarse delivery attributes only) \\
\cellcolor{Emerald!30}T7 & AISRC &
Whisper large-v3 / emotion2vec / VoxCPM2 Controllable Cloning &
CAMEO prompt bank; reference language matches source &
Language-matched emotional reference + text instruction \\
\cellcolor{Emerald!70}T18-1 & RocknRiver &
Whisper / emotion2vec / IMS Toucan + HiFi-GAN (Track~1 fine-tuned model, unchanged) &
Single fixed multilingual reference; neutral-only prosody normalization &
Fine-tuned BM3 prosody for non-neutral speech \\
\cellcolor{Emerald!70}T18-2\noncomp{} & RocknRiver &
Whisper / emotion2vec / IMS Toucan + HiFi-GAN (Track~1 fine-tuned model, unchanged) &
921-speaker reference pool (train-clean-360); farthest-point sampling against previously assigned utterances &
As T18-1 \\
\cellcolor{Emerald!70}T24 & Caramelo &
Whisper large-v3 / emotion2vec / VoxCPM2 &
Language-specific voice banks (CAMEO fr/es/de); reference language matches source &
Top-50 emotion-similarity retrieval \\
\cellcolor{Emerald!70}T37-1 & SHIVA &
Whisper large-v3 / Qwen3-TTS Voice Design &
Utterance-level random draw from a 100-description voice pool &
None (privacy/WER-oriented) \\
\cellcolor{Emerald!30}T37-2 & SHIVA &
Whisper large-v3 / \texttt{emotion2vec\_base} / Qwen3-TTS Voice Design &
Language label given to ASR; emotion instruction as in Track~1 &
Fixed emotion-instruction phrase \\
\addlinespace[2pt]
\rowcolor{Gray!10}
\multicolumn{5}{@{}p{17.8cm}@{}}{\textit{Component usage (7 systems)}\quad
\textbf{ASR:}
\bubl{ForestGreen}{5}{Whisper large-v3}\quad
\textbf{SER:}
\bubl{ForestGreen}{5}{emotion2vec}\quad
\textbf{TTS:}
\bubl{ForestGreen}{3}{VoxCPM2}\;
\bubl{ForestGreen}{2}{Qwen3-TTS}\;
\bubl{ForestGreen}{2}{IMS Toucan}\quad
\textbf{Control:}
\bubl{ForestGreen}{4}{reference audio}\;
\bubl{ForestGreen}{3}{voice-design / instruction prompt}\quad
\textbf{Lang.\ handling:}
\bubl{ForestGreen}{2}{language-matched references}\;
\bubl{ForestGreen}{1}{language-aware prompts}} \\
\midrule
\multicolumn{5}{@{}l}{\textit{(2) Disentanglement VC}} \\
\cellcolor{Gray!5}T11 & AI4AI &
BM1 backbone: Soft-HuBERT / ECAPA / YAAPT + HiFi-GAN &
Log-F0 Z-score to gender-target statistics; temperature-weighted farthest pooling + perturbation &
None explicit \\
\cellcolor{Gray!5}T13 & SpeechTek &
mHuBERT-147 discrete units ($K{=}1000$) / ECAPA / CREPE + emotion2vec + HiFi-GAN &
Discrete content bottleneck; vocoder retrained on a multilingual VoxPopuli mixture &
emotion2vec via dual AdaIN \\
\addlinespace[2pt]
\rowcolor{Gray!10}
\multicolumn{5}{@{}p{17.8cm}@{}}{\textit{Component usage (2 systems)}\quad
\textbf{Content:}
\bubl{BurntOrange}{1}{mHuBERT-147 units}\;
\bubl{BurntOrange}{1}{Soft-HuBERT}\quad
\textbf{Speaker:}
\bubl{BurntOrange}{2}{ECAPA}\quad
\textbf{F0:}
\bubl{BurntOrange}{1}{YAAPT}\;
\bubl{BurntOrange}{1}{CREPE}\quad
\textbf{Vocoder:}
\bubl{BurntOrange}{2}{HiFi-GAN}\quad
\textbf{Anonymization:}
\bubl{BurntOrange}{1}{pool swap}\;
\bubl{BurntOrange}{1}{weighted pooling + F0 transform}} \\
\midrule
\multicolumn{5}{@{}l}{\textit{(3) Generative VC}} \\
\cellcolor{Gray!5}T23\textsuperscript{\ensuremath{\dagger}}  & DKU &
Seed-VC v2 + BigVGAN v2 &
Zero-retuning transfer of the Track~1 configuration (training-free, no parameter updates) &
None explicit \\
\addlinespace[2pt]
\rowcolor{Gray!10}
\multicolumn{5}{@{}p{17.8cm}@{}}{\textit{Component usage (1 system)}\quad
\textbf{Backbone:}
\bubl{Violet}{1}{Seed-VC v2 (AR + CFM)}\quad
\textbf{Vocoder:}
\bubl{Violet}{1}{BigVGAN v2}\quad
(entirely inference-time, no parameter updates)} \\
\bottomrule
\end{tabular}
\end{table*}

\section{Submitted anonymization systems}
\label{sec:systems}

The challenge attracted 40 registered teams from academic and
industrial organizations across 17 countries.
Of these, 13 teams submitted 23 anonymization systems:
13 for Track~1 (English anonymization) and 10 for Track~2
(multilingual anonymization).
Participating teams are listed in Table~\ref{tab:teams}.
Submitted systems are grouped into three families,
illustrated in Figure~\ref{fig:frameworks}.

{(1) ASR+TTS systems}
(\textbf{T3}, \textbf{T7}, \textbf{T15}, \textbf{T18},
\textbf{T24}, \textbf{T32}\noncomp{}, \textbf{T37})
combine transcription and speech synthesis, usually with
explicit emotion estimation.
Systems differ mainly in how the pseudo-speaker and
emotion are specified, using reference audio, voice-design
instructions, fixed voices, or learned emotion embeddings.
Several use pretrained zero-shot TTS, while \textbf{T18} is a
fine-tuned version of the \textbf{BM3} baseline.
In Track~2, \textbf{T3} and \textbf{T37-1} omit explicit SER.
\textbf{T15} applies ASR+TTS to speech classified as neutral. 
For speech classified as non-neutral, \textbf{T15-1} uses copy-synthesis, while \textbf{T15-2} leaves the speech unchanged.
{(2) Disentanglement-based VC}
(\textbf{T1}, \textbf{T2}\noncomp{}, \textbf{T11},
\textbf{T12}, \textbf{T13})
uses an analysis--synthesis pipeline that modifies or removes
speaker representations while retaining content and,
where used, prosodic features.
Systems differ mainly in their content bottlenecks,
pseudo-speaker construction, and speaker-adversarial training.

{(3) Generative VC}
(\textbf{T23\textsuperscript{\ensuremath{\dagger}}})\footnote{T23\textsuperscript{\ensuremath{\dagger}} is the only submission
in this family. It is categorized separately because anonymization is controlled during generation rather than through explicit modification of a speaker representation.}
uses inference-time guidance and random-target conditioning
with a frozen Seed-VC~v2 model~\cite{liu2024zero} to reduce
source-speaker influence.

Tables~\ref{tab:summary_track1} and~\ref{tab:summary_track2} summarize the major technical components of the Track~1 and Track~2 systems, respectively. Additional implementation details are provided in Appendices~\ref{ssec:track1_systems} and~\ref{ssec:track2_systems} for Track~1 and Track~2, respectively.\footnote{Noncompliance with the challenge requirements is indicated by a red asterisk (\noncomp{}) and discussed further in the appendix, where reasons for noncompliance are \hl{highlighted}.}
The main trend is a shift from disentanglement-based VC toward ASR+TTS cascades using pretrained synthesis models. Within this family, the principal design choices concern target-voice selection and emotion conditioning rather than new synthesis architectures.

\begin{figure*}[!t]
  \centering
  \paperfigure[width=0.95\textwidth]{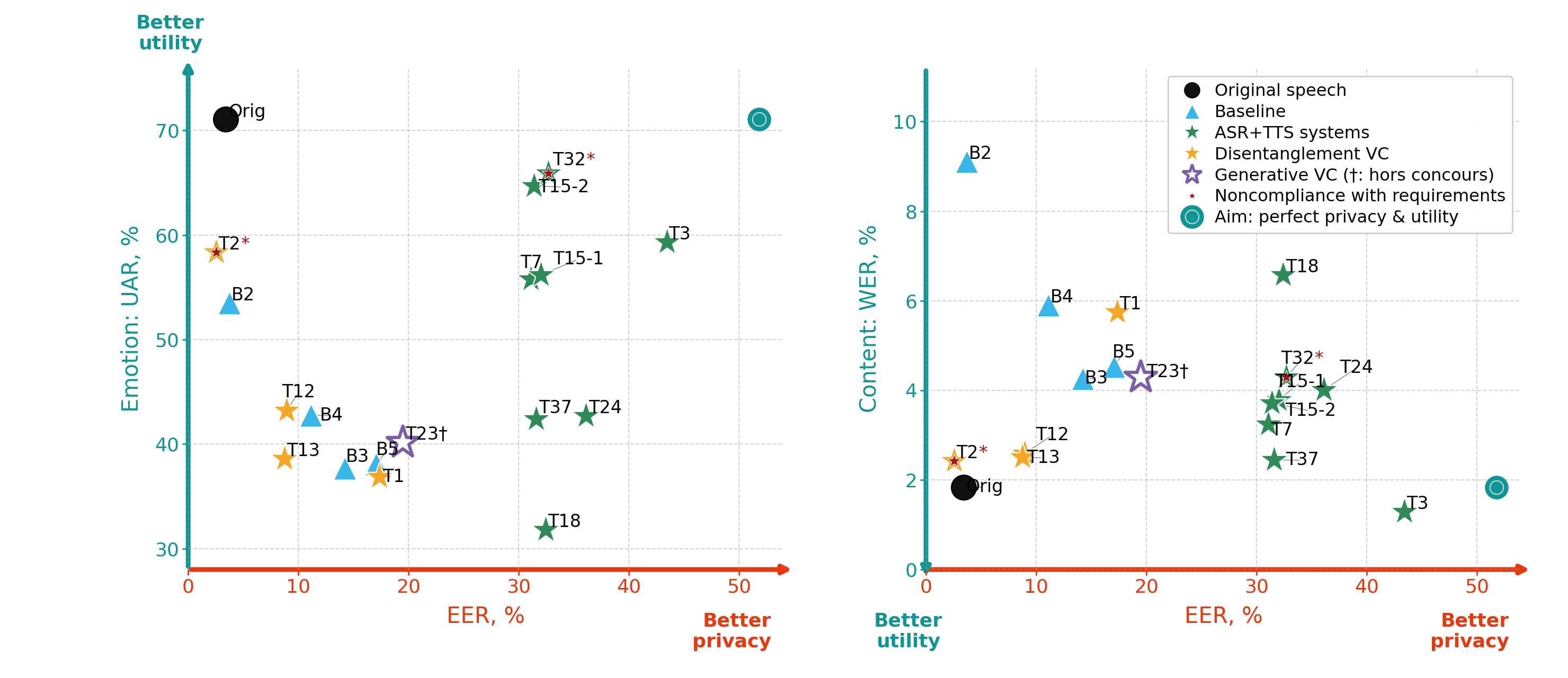}
  \caption{Track~1 privacy--utility on the English evaluation sets. Anonymized-speech EER uses the semi-informed attacker; 
  ``Orig''  denotes results on the original (unprotected) speech.
  Left: emotion (\uar{}). Right: content (\wer{}; lower is better). Numerical values are given in Table~\ref{tab:results_track1}
in Appendix~\ref{app:scores}. A dagger marks the hors concours submission;
red asterisks mark noncompliant submissions.}
  \label{fig:results_t1}
\end{figure*}

\begin{figure*}[!t]
  \centering
  \paperfigure[width=0.95\textwidth]{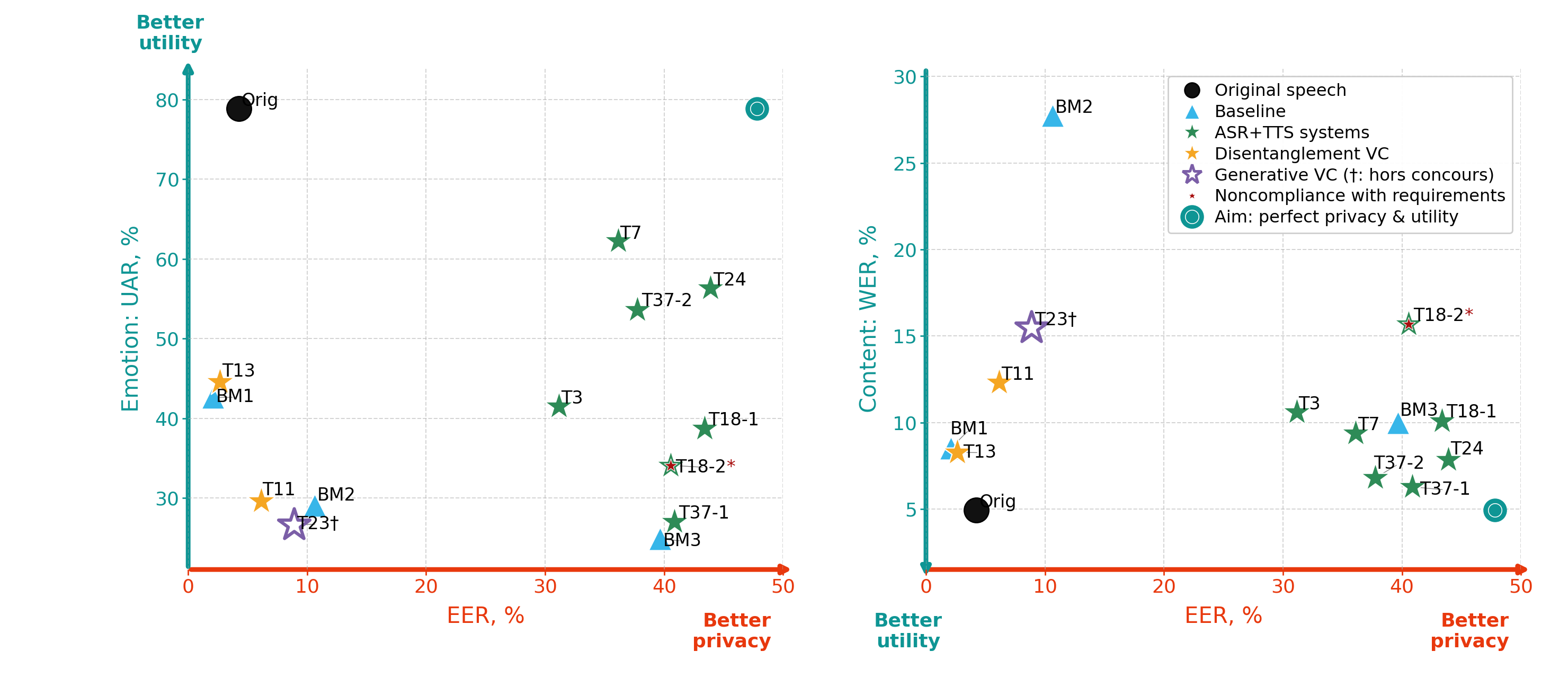}
  \caption{Track~2 privacy--utility. Anonymized-speech EER uses the semi-informed attacker; 
  ``Orig''  denotes results on the original (unprotected) speech, with EER computed using $\mathrm{ASV}_{\mathrm{base}}$.
  Left: \uar{}; right: \wer{} (lower is better). \eer{} and \wer{} are averaged over languages; \uar{} is averaged over emotion classes with all languages pooled. Numerical values are given in Table~\ref{tab:results_track2} in Appendix~\ref{app:scores}.}
  \label{fig:results_t2}
\end{figure*}

\section{Results}
\label{sec:results}
Summaries of results in terms of utility (\wer{},~\% or \uar{},~\%) against privacy (semi-informed \eer{},~\%) are illustrated in Figure~\ref{fig:results_t1} (Track~1) and Figure~\ref{fig:results_t2} (Track~2).\footnote{Exact numerical scores for every system are reported in Tables~\ref{tab:results_track1} and~\ref{tab:results_track2} in Appendix~\ref{app:scores}.}
Submitted systems are those of Section~\ref{sec:systems}, while baselines are those of Section~\ref{sec:baselines}.
Unless noted otherwise, all results reported in this section are derived from the organizers' independent re-evaluations of anonymized speech submitted for each system. 
To ensure that all systems were compared under consistent evaluation conditions, we independently re-evaluated the submitted anonymized speech using NVIDIA A6000 GPUs and the same evaluation scripts used by participants.
\subsection{Privacy across categories}
\label{ssec:privacy_categories}
\label{ssec:track1_results}
\label{ssec:track2_results}

Systems are ranked by \wer{} (the lower the better) and by \uar{} (the higher the better) for four privacy categories defined by minimum semi-informed \eer{} thresholds of 10\%, 20\%, 30\%, and 40\% for the evaluation set as described in Section~\ref{sec:eval-rank}.
The \eer{} for original, unprotected speech is 3.41\% in Track~1 and 4.25\% in Track~2.

\textbf{Track~1} -- 
The first observation is that 
all seven compliant ASR+TTS systems obtain \eer{}s above the threshold of 30\%. Among ranked non-ASR+TTS submissions, only \textbf{T1} meets the minimum threshold of 10\%, with an \eer{} of 17.35\%. Among all ranked systems,
only \textbf{T3} reaches the threshold of 40\% (\eer{} of 43.43\%). The same system has the lowest \wer{} (1.29\%).
\textbf{T15-2} has the highest \uar{} (64.69\%) among ranked systems in the 10\%, 20\%, and 30\% categories.
These results stem partly from the selective treatment of non-neutral speech and are discussed further in Section~\ref{sec:limitations}. Results for the noncompliant \textbf{T2}\noncomp{} and \textbf{T32}\noncomp{} systems, though  also shown, are excluded from ranking.
System \textbf{T23\textsuperscript{\ensuremath{\dagger}}} achieves an
\eer{} of 19.46\%, close to the 20\% \eer{} threshold. Among the baselines, \textbf{B3}, \textbf{B4} and \textbf{B5} meet the 10\% threshold, but none is above the 20\% threshold.

\textbf{Track~2} -- Six compliant ASR+TTS systems meet the 10\%, 20\%, and 30\% \eer{} thresholds, and three of them reach 40\%: \textbf{T24} (43.90\%), \textbf{T18-1} (43.38\%) and \textbf{T37-1} (40.86\%). \textbf{T37-1} has the lowest \wer{}  (6.28\%) in all four categories. In terms of \uar{}, \textbf{T7} has the highest score (62.22\%) in the first three categories, while \textbf{T24} leads on \uar{} in the 40\% category (56.34\%). \textbf{T18-2}\noncomp{} also exceeds the 40\% EER threshold but is noncompliant. Results for all disentanglement-based VC systems, namely \textbf{T11} and \textbf{T13}, and the generative VC system 
\textbf{T23\textsuperscript{\ensuremath{\dagger}}} remain below 10\%. Among baselines, \textbf{BM2} meets the 10\% threshold, while \textbf{BM3} meets the 30\% threshold.

\subsection{Comparative performance by system type}
\label{ssec:by_type}

\subsubsection{ASR+TTS}
The cascaded systems combine the highest observed privacy scores with widely varying utility. 
Their high privacy \eer{} values may be due to a narrower information bottleneck---there is less speaker-related information in text content than in the intermediate latent features of other types of anonymization systems. The variation in utility, however, may be attributed to differences in target-voice selection and emotion conditioning strategies. For example, 
\textbf{T3} combines voice-design prompts with ASR+SER candidate selection and specific prompts for reducing the speaking rate of utterances belonging to the \emph{sad} class.
\textbf{T18} is a fine-tuned variant of the \textbf{BM3} synthesizer trained with multiple objectives, and it exhibits the highest Track~1 cascade \wer{} and lowest \uar{}. 
Because these systems differ in several components, we cannot determine which specific design choices account for differences in performance.

The two variants of \textbf{T37} submitted to Track~2 illustrate the influence of synthesis instructions. The replacement of a random voice-description prompt with an emotion-style prompt may have contributed to the increase in \uar{} 
from 26.97\% to 53.60\%, as well as higher \wer{} and lower \eer{} values. The reference-based systems \textbf{T7} and \textbf{T24} achieve a higher \uar{} than \textbf{BM3}, while both meet the 30\% privacy threshold.
These results show that stronger emotion preservation is possible at this privacy level using emotion-matched prompts or references.

\subsubsection{Disentanglement VC}
These systems modify or remove speaker representations while retaining content features and, in some cases, source prosody.
Their privacy scores remain below the 20\% threshold for Track~1 and below 10\% for Track~2.
For Track~1, \textbf{T1}'s extension of \textbf{B5} improves the \eer{} by 0.30 percentage points.
The low \eer{}s indicate poorer privacy than for  ASR+TTS submissions,
but do not reveal whether the attack models rely on
linguistic content, prosody or other acoustic cues. 
Strong content preservation can be obtained for Track~1, for example by \textbf{T12} (\wer{} 2.59\%). For Track~2, though, \textbf{T13}'s \wer{} of 8.27\% and \uar{} of 44.56\% are substantially degraded relative to the original speech (4.93\% and 78.90\%).

\subsubsection{Generative VC}

The \textbf{T23\textsuperscript{\ensuremath{\dagger}}} system achieves \eer{} values of 19.46\%
in Track~1 and 8.88\% in Track~2, exceeding the performance of disentanglement-based VC systems for both tracks. 
Its privacy advantage may be associated with the use of both token-based representations, which may retain less speaker-specific information than SSL features, 
and inference-time guidance designed to reduce the influence of source-speaker conditioning during generation. 
However, for Track~2, the \wer{} reaches 15.46\%, and emotion recall
is concentrated in the neutral class. The English-only reference pool and the lack of explicit emotion conditioning may contribute to these utility limitations, although further ablations are needed to verify this hypothesis.

\subsection{Utility metrics analysis}
\label{ssec:utility}

\subsubsection{Linguistic content preservation (\wer{})}

The \wer{} values for unprocessed evaluation data are 1.84\% for Track~1 and 4.93\% for Track~2. For Track~1, \textbf{T3} achieves 1.29\%, below the value for the original speech. \wer{} estimates are 
derived using ASR and do not establish improved intelligibility for human listeners. \wer{} estimates for several other systems are also close to that for original speech, including \textbf{T37} (2.45\%), \textbf{T13} (2.51\%) and \textbf{T12} (2.59\%). The lowest Track~2 average, 6.28\% for \textbf{T37-1}, is 1.35 percentage points above the original.

Language differences are also substantial. For \textbf{T3}, the \wer{} is 4.51\% for English, 12.40\% for German, and 14.74\% for French.
The evaluation does not isolate the influences of the ASR model used for anonymization, the speech synthesizer, the ASR model used for evaluation and to compute the WER, or language-specific data. 

\subsubsection{Emotion preservation (\uar{})}

The \uar{} for original evaluation data is 71.06\% for Track~1 (\textit{IEMOCAP}) and 78.90\% for Track~2 (\textit{EmoTrack2}).
For Track~1, \textbf{T15-2} achieves the highest \uar{} among compliant submissions (64.69\%), but leaves speech classified as non-neutral unchanged. \textbf{T3} reaches 59.35\% by resynthesizing speech using
style prompts and candidate selection.
\footnote{
How different approaches to emotion preservation affect the privacy protection is discussed in Section~\ref{sec:limitations}.}
At the lower end of the range for ASR+TTS submissions, \textbf{T18} achieves
31.81\%. Although \textbf{T32}\noncomp{} achieves 65.94\%, it uses
reference material from the evaluation corpus, i.e., \textit{IEMOCAP}, and is therefore excluded from ranking as noncompliant.

For Track~2, \textbf{T7}, \textbf{T24} and \textbf{T37-2} achieve the highest \uar{}s (62.22\%, 56.34\% and 53.60\%). 
Among ranked systems meeting the 40\% privacy threshold, namely \textbf{T18-1}, \textbf{T24}, and \textbf{T37-1}, emotion utility differs by 29.37 percentage points between \textbf{T24} and \textbf{T37-1}. This indicates that using ASR+TTS is not a sufficient condition to achieve good emotion preservation.

\begin{figure}[t]
  \centering
  \paperfigure[width=\columnwidth]{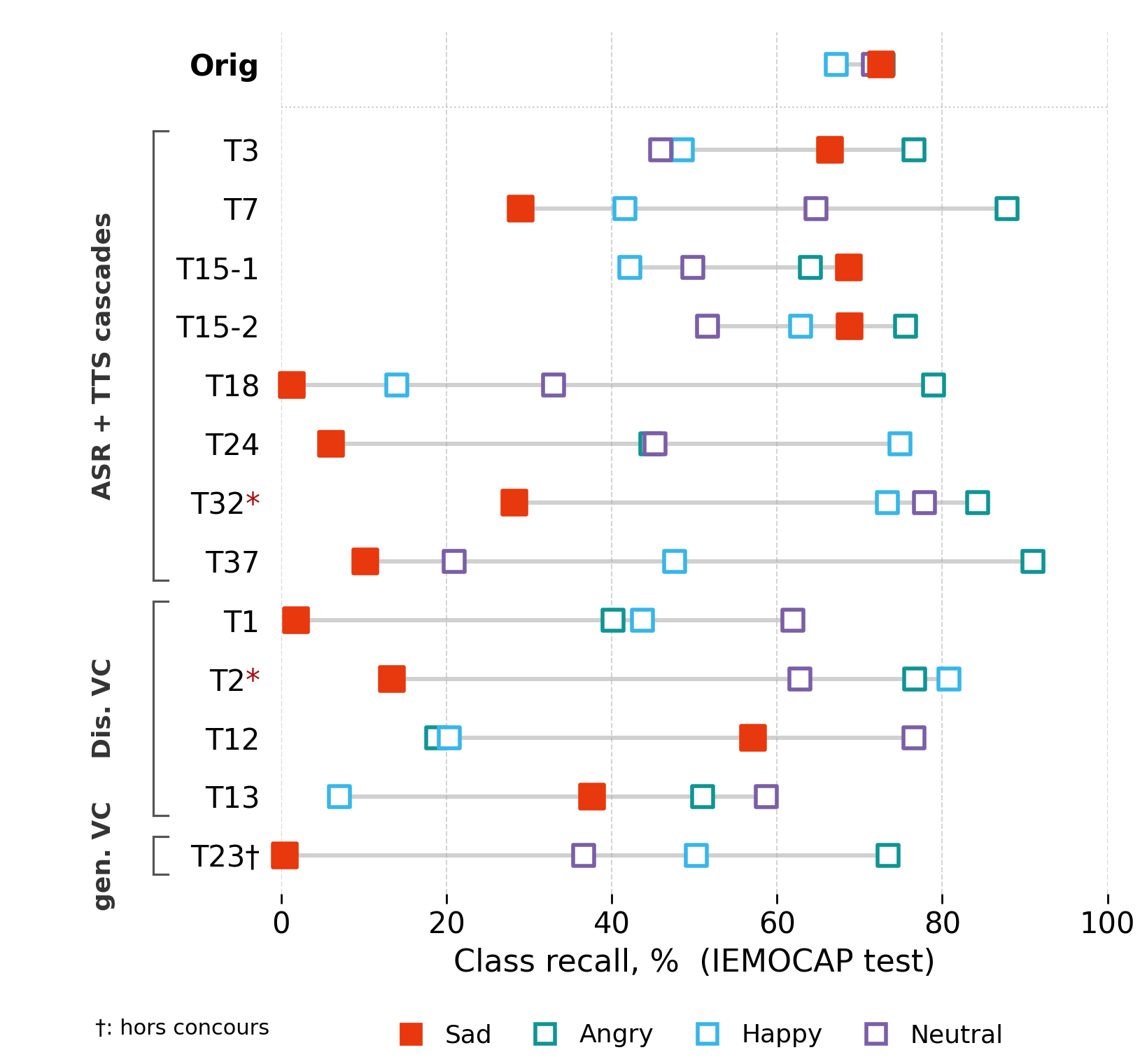}
  \caption{Track~1 per-system breakdown on the evaluation set (reproduced
  figures): per-class emotion recall on \textit{IEMOCAP}, \emph{sad} filled.
  Grey segments span the range across emotion classes.} 
  \label{fig:track1_emo}
\end{figure}

\begin{figure*}[t]
  \centering
  \paperfigure[width=\textwidth]{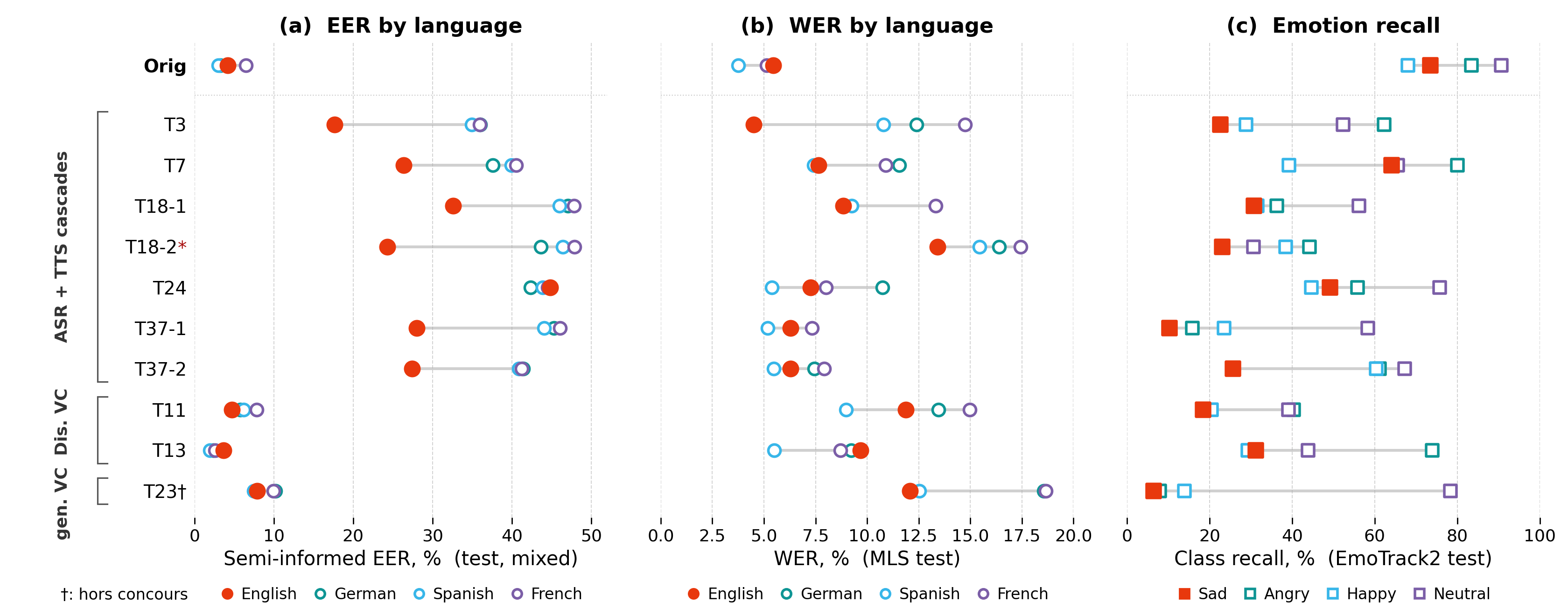}
  \caption{Track~2 per-system 
  results
  on the evaluation set 
  (a)~\eer{} by language (semi-informed for anonymized speech), 
  ``Orig''  denotes results on the original (unprotected) speech.
  (b)~\wer{} by language;
  (c)~per-class emotion recall on \textit{EmoTrack2} with all languages pooled.
  Grey
  segments span the range across languages (a, b) or emotion classes (c).}
  \label{fig:track2_lang_emo}
\end{figure*}

Figures~\ref{fig:track1_emo} and~\ref{fig:track2_lang_emo}(c) break \uar{} into per-class recall. For original speech, class recalls range from 67.2\% to 72.8\% in Track~1 and from 68.1\% to 90.6\% in Track~2. Anonymization does not treat them equally. In particular, the recall of the \emph{sad} class is severely reduced for several systems in both tracks. While the recall of the \emph{sad} class for original speech is 72.6\% (Track~1) and 73.5\% (Track~2), for several anonymization systems, the \emph{sad} emotion is worst-preserved (Track~1: \textbf{T23\textsuperscript{\ensuremath{\dagger}}} 0.5\%, \textbf{T18} 1.3\%, \textbf{T1} 1.8\%, \textbf{T24} 6.0\%, \textbf{T37} 10.2\%; Track~2: \textbf{T23\textsuperscript{\ensuremath{\dagger}}} 6.4\%, \textbf{T37-1} 10.3\%). In contrast, the \emph{angry} class is the best preserved for most ASR+TTS systems (up to 91.0\% for \textbf{T37} and 87.8\% for \textbf{T7} for Track~1). One hypothesis is that resynthesis attenuates low-arousal prosodic cues associated with the \emph{sad} emotion, such as slower speaking rate, lower energy and reduced F0 range, but preserves more salient cues associated with the \emph{angry} class. The present evaluation does not test this mechanism directly, and changes in SER predictions may also reflect the recognizer's response to synthetic speech.

Higher recall on \emph{sad} is observed for systems with different designs. 
\textbf{T15-1} and \textbf{T15-2} achieve 68.7\% and 68.8\%, respectively. For speech classified as non-neutral, \textbf{T15-1} applies copy-synthesis with the original speaker embedding, while \textbf{T15-2} leaves it unchanged.
\textbf{T3} generates \emph{sad} utterances with reduced speaking rate (66.4\%), and \textbf{T12} uses a quantized content representation (57.1\%). The ASR+TTS systems using reference audio, \textbf{T7} and \textbf{T24}, achieve recall rates of 29.0\% and 6.0\% for \emph{sad} in Track~1 when using emotion-matched references. For Track~2, they reach 64.1\% with language-matched \textit{CAMEO} references and 49.2\% with top-50 emotion-similarity retrieval, respectively. Reference material, evaluation corpora and SER models differ between tracks, so this comparison does not isolate the contribution of reference conditioning. The emotion-style variant of \textbf{T37} raises recall rates for \emph{sad} from 10.3\% to 25.6\%, remaining below results for \textbf{T7} and \textbf{T24}. These comparisons motivate closer examination of reference selection and prosodic realization, but do not isolate their individual effects.

Additional emotion-preservation metrics, described by Nguyen et al.~\cite{nguyen26b_odyssey}, particularly mean Euclidean distance (MED) and mean cosine similarity (MCS) between the emotion embeddings of original and anonymized utterances, broadly agree with the \uar{} ranking (Table~\ref{tab:soft_emotion} in Appendix~\ref{app:emotion_metrics}).
Agreement is lower for mean Kullback--Leibler divergence (MKLD) between SER posterior distributions, especially for Track~1, suggesting that preservation of these distributions and emotion-class recognition provide complementary views of system performance. Nonetheless, these correlations alone do not establish which metric better reflects perceived emotion preservation.

\subsection{Cross-language privacy differences}
Figure~\ref{fig:track2_lang_emo} shows the results for each language in Track 2. 
Cross-language differences are observed across all three system families, with the magnitude of these differences varying considerably across systems.
Among the four languages, 
for all ASR+TTS systems except \textbf{T24}, English yields the lowest \eer{} (Figure~\ref{fig:track2_lang_emo}(a)), indicating stronger privacy protection for other evaluated languages. In contrast, \textbf{T24} achieves relatively consistent privacy performance across all languages, with the \eer{} ranging from 42\% to 45\%. These observations highlight differences in cross-language privacy performance among anonymization systems, although the effects of system design, attacker training data, and evaluation conditions cannot be disentangled from the current results.

\section{Future directions}
\label{sec:limitations}

\subsection{Towards a common corpus for joint EER, WER, and UAR evaluation}
Privacy and content utility are evaluated on data from \textit{LibriSpeech} or \textit{MLS}, while emotion utility is measured on \textit{IEMOCAP} or \textit{EmoTrack2}. Different corpora were used because no single corpus was found to be suitable for the joint evaluation.
However, favorable privacy and emotion scores on separate
corpora do not necessarily indicate that both objectives can be met for the same set of utterances.

Results for the pair of \textbf{T15} variants provide a concrete example.
Both variants first classify the input speech as either emotionally neutral or non-neutral.
ASR+TTS is applied to neutral speech.
For speech classified as non-neutral, \textbf{T15-1} applies copy-synthesis using the original speaker embedding, while \textbf{T15-2} leaves the speech unchanged, preserving emotional content but providing little-to-no improvement to privacy.
The participants report that only 9.3\% of the LibriSpeech development utterances and 13.5\% of the test utterances are classified as non-neutral.\footnote{We thank Jiusi Zheng
and the \textbf{T15} team for providing these statistics.}
Most LibriSpeech utterances therefore undergo ASR+TTS processing, which improves privacy.
On \textit{IEMOCAP}, utterances classified as non-neutral undergo copy-synthesis with the original speaker embedding in \textbf{T15-1}, or are left unchanged in \textbf{T15-2}.
These processing paths favor emotion preservation without explicitly replacing the source speaker identity. 
Although both variants comply with the challenge rules, they selectively choose how to anonymize each dataset partition, maximizing different metrics on different data.

Such emotion-selective processing is nonetheless not compatible with a default, consistent requirement to protect privacy. 
This example motivates joint privacy and utility evaluation on a common corpus containing both emotional and neutral speech.

\subsection{Coverage of speaker re-identification attacks}
\label{ssec:attacker_types}
Speaker information may be leaked in other ways, depending on the anonymization approach. 
Linguistic content is particularly relevant to ASR+TTS systems. 
Although the transcript produced by the ASR module carries no acoustic information, it may still contain speaker-discriminative information, e.g.\ vocabulary preferences, sentence structure and the like.

In fact, the privacy leakage via the transcripts is demonstrated in a post-challenge analysis.
We trained a text-only speaker-verification attacker model
using ground-truth transcripts, following~\cite{gaznepoglu2025you}.\footnote{
Training was performed using the transcripts of the \textit{LibriSpeech train-clean-360} dataset for Track~1 and those of the corresponding language-specific \textit{MLS} training
partition for Track~2. Other details can be found in Appendix~\ref{app:attacker_transcript}.}
Verification is performed using the cosine similarity computed between the embeddings of the enrollment and trial transcripts. 
Results in Table~\ref{tab:reference_content_eer} show that the use of transcripts alone supports speaker linking in both tracks, likely in this case because each speaker's reading material contains distinctive linguistic
cues~\cite{franzreb2026content}. 

Likewise, anonymization systems that retain source timing or prosodic features may remain vulnerable to attacks exploiting these cues, including phoneme-duration patterns~\cite{tomashenko2025analysis,tomashenko2025exploiting}, even though such attacks may be less relevant to ASR+TTS systems that regenerate timing and prosody independently of the source speech. Therefore, a future direction is to assess privacy protection performance using a diverse set of attacker models in addition to the ASV-based one.

\subsection{Assessing variation in privacy protection across speakers}
A further consideration is variation in privacy across speakers.
A high overall \eer{} does not imply that every speaker is equally well protected.
Speaker-level linkability analysis in the first edition of the VoicePrivacy Attacker Challenge revealed substantial variation across speakers, with protection depending on both the anonymization system and the attacker~\cite{tomashenko2026attacker_csl,tomashenko2024first,tomashenko2025first}.
These findings motivate complementing aggregate scores with speaker-level and worst-case assessments that account for variation across anonymization systems and evaluated attackers~\cite{dufour26_interspeech,wang2026worstcase}.

\begin{table}[t]
\centering
\caption{Content-only test EER (\%) using original reference transcripts. No acoustic features or transcripts recovered from anonymized speech are used.}
\label{tab:reference_content_eer}
\small
\begin{tabular}{@{}llr@{}}
\toprule
\textbf{Track} & \textbf{Language} & \textbf{EER} \\
\midrule
Track~1 & English & 34.81 \\
\midrule
\multirow{4}{*}{Track~2} & English & 19.11 \\
 & German & 25.58 \\
 & Spanish & 26.33 \\
 & French & 26.10 \\
\bottomrule
\end{tabular}
\end{table}

\subsection{Broader application coverage}
Utility requirements depend on the intended downstream task~\cite{meyer2025usecases}. 
The current evaluation covers a limited range of speaking
conditions: privacy and content utility are assessed on read speech, while emotion utility is assessed on corpora selected for their emotional content.
The ASR+TTS systems depend on accurate transcriptions and, when used, also emotion estimates.
Under background noise, or with spontaneous speech or only subtle emotion cues, speech and emotion recognition errors may propagate to TTS, yielding fluent speech with incorrect content or unmatched emotional delivery. 
These conditions were not evaluated, so the results do not
establish utility performance or system rankings under
such conditions.

Conversational evaluation data covering such conditions, with transcripts, emotion labels and sufficient speakers, are essential to assess anonymization performance in this case. 
Runtime, latency and streaming performance were also not evaluated; recent work on emotion-preserving streaming anonymization~\cite{kuzmin26_interspeech} motivates their consideration in future challenge editions. 
The preservation of fine-grained acoustic attributes needed by other downstream tasks, such as clinical speech biomarker analysis, is another future direction.

A further direction is the use of anonymized speech as input to audio large language models (LLMs), 
which perform a wide range of tasks from a single audio input. Future work could examine whether
audio LLMs retain their task performance on anonymized speech relative to unprotected speech, excluding tasks that inherently depend on speaker identity. Such an examination would require evaluating anonymized speech across a broad set of downstream tasks, beyond the ASR and SER tasks considered in this challenge.

\subsection{Addressing cross-language variation in privacy}

Track~2 privacy categories are determined by the \eer{} averaged
across languages. Meeting a category threshold therefore does not
imply that the threshold is met in every language. Although our
per-language analysis reveals cross-language differences, these are
not reflected in the aggregate privacy categories. Future editions
could explore ranking criteria that account for such variation,
particularly for applications requiring consistent privacy protection
across languages.

\section{Conclusion}
\label{sec:conclusion}
The VoicePrivacy 2026 Challenge required systems to hide speaker identity from semi-informed speaker-verification attackers, in English and also other languages for the first time, while preserving content and emotion.
Three observations follow from the analyses of challenge submissions.
First, systems based on the ASR+TTS architecture deliver the highest privacy protection 
for both tracks, even if \eer{}s remain below 50\%.
Second, English yields the lowest \eer{} for every Track~2 cascade except \textbf{T24}.
Attacker training data, pretraining language and evaluation sets naturally differ across languages, so this pattern does not establish that anonymization itself is weaker in English or that training-set size alone explains the gap.
Third, several systems substantially degraded the \emph{sad} emotion after anonymization,
while emotion preservation performance varies widely within the ASR+TTS cascade family.
Whether comparable privacy can be achieved while retaining richer acoustic information remains an open question.
These findings motivate three priorities for future editions: joint privacy and utility evaluation on the same emotional and neutral utterances, better-balanced attacker training resources across languages, and complementary emotion-preservation measures alongside the unweighted average recall.

\section*{Acknowledgment}

The VoicePrivacy 2026 Challenge was dedicated to the memory
of our colleague Emmanuel Vincent, whose pioneering work
and leadership were instrumental in establishing the
VoicePrivacy initiative. His contributions shaped every
edition of the challenge, including the design of
VoicePrivacy 2026.

We thank Junyi Peng from Brno University of Technology for conducting the BGE-based text-only speaker verification experiments.

This work was conducted in the context of the Inria--NII TrustedSpeech Associate Team and was partially supported by the French National Research Agency (ANR) under the Speech Privacy project and the IPoP project of the Cybersecurity PEPR, and  the
Cluster IA Grand Est ENACT 
(\url{https://cluster-ia-enact.ai/}). Parts of this work were also funded by the German Research Foundation (DFG) under the project Multilingual Controllable Voice Privacy (VoiPy), project number 533241795, and JST PRESTO Grant JPMJPR23P9, Japan.

Some baseline experiments were carried out using the Grid'5000 testbed, supported by a scientific interest group hosted by Inria and including CNRS, RENATER and several universities as well as other organizations (see \url{https://www.grid5000.fr/}). Some baseline experiments were conducted using the TSUBAME4.0 supercomputer at Institute of Science Tokyo.

\clearpage 
\nocite{kim2021conditional,chen2023unified,cameo,bge-m3,panariello2025risks}

\bibliographystyle{IEEEtran}
\IfFileExists{main.bib}{\bibliography{main}}{}

\clearpage
\appendix
\subsection{Description of systems in Track~1}
\label{ssec:track1_systems}
 \begin{table*}[!t]
\centering
\caption{Emotion-to-style mapping used by the instruction-based TTS systems. 
Each system maps the predicted emotion to a natural-language description that conditions the TTS backbone. 
\textbf{T3}, \textbf{T7}, \textbf{T24} and \textbf{T32}\noncomp{} map onto the four evaluation classes; \textbf{T37} keeps seven classes. 
\textbf{T24} embeds the cue in a randomized voice-design template (age group, gender and delivery verb are sampled per utterance; the instruction always contains an emotion-preserving phrase naming the mapped emotion word, and the class-specific prosodic cue shown here is added with 50\% probability). \textbf{T32}\noncomp{} is the exception: 
fixed reference prompts come from one IEMOCAP speaker\noncomp{}, with an additional text instruction for \emph{angry} and the zero-shot cloning path for the other three classes. ``$\rightarrow$'' marks labels that a system folds into another class.}
\label{tab:emomap}
\footnotesize
\begin{tabular}{@{}l p{2.6cm} p{2.5cm} p{2.6cm} p{2.6cm} p{2.6cm}@{}}
\toprule
\textbf{Emotion} & \textbf{T3} & \textbf{T7} & \textbf{T24} & \textbf{T32}\noncomp{} & \textbf{T37}  \\
\midrule
neutral   & \textit{neutral and conversational}              & \textit{neutral, calm, flat voice}            & \textit{balanced pacing, even intonation}   & fixed reference audio (cloning) & \textit{a calm and gentle tone}          \\
sad       & \textit{subdued, gentle, low-energy, slower-paced} & \textit{deeply sad, sorrowful, trembling voice} & \textit{slower pacing, subdued delivery} & fixed reference audio (cloning) & \textit{sadness, soothing and subdued tone}  \\
angry     & \textit{tense, firm, energetic, but not distorted} & \textit{furious, shouting, intense voice}      & \textit{firm emphasis, sharper intonation} & \textit{clearly angry voice, tense energy, sharp emphasis, forceful pace} & \textit{anger, intense and serious tone}   \\
happy     & \textit{warm, bright, expressive, positive}       & \textit{very happy, excited, cheerful voice}   & \textit{bright intonation, lively energy} & fixed reference audio (cloning) & \textit{happiness, cheerful and lively tone} \\
surprised & ($\rightarrow$ neutral)                  & ($\rightarrow$ happy)                & ($\rightarrow$ neutral) & ($\rightarrow$ neutral) & \textit{surprise, lively and startled} tone  \\
disgusted & ($\rightarrow$ angry)                    & ($\rightarrow$ angry)              & ($\rightarrow$ angry)   & ($\rightarrow$ angry) & \textit{disgust, cold and dismissive tone} \\
fearful   & ($\rightarrow$ sad)                      & ($\rightarrow$ sad)                 & ($\rightarrow$ sad)      & ($\rightarrow$ sad) & \textit{fear, tense and uneasy tone}    \\
\bottomrule
\end{tabular}
\end{table*}

\subsubsection{ASR + TTS cascades}

\paragraph{\textbf{T3} -- Voicecode} 
Whisper large-v3 supplies the transcript, while a delivery analysis estimates broad gender, speaking-rate, energy and pitch categories. For emotional speech, emotion2vec predictions are mapped to style instructions (Table~\ref{tab:emomap}). VoxCPM2 synthesizes the transcript in voice-design mode with a mandatory target-gender flip. Candidate selection combines transcript-faithfulness and emotion checks against predictions from the source speech, without ground-truth transcripts or emotion labels. \emph{Sad}-specific slow-down candidates are included to improve emotion recognition.

 \paragraph{\textbf{T7} -- AISRC}
The cascade combines an emotion-matched audio reference with a text instruction. The emotion2vec predictions are grouped into the four evaluation classes. References are selected from \textit{CREMA-D} by annotated emotion and re-scored with emotion2vec; high-scoring utterances from one speaker are concatenated into an 8-second reference. VoxCPM2 synthesizes the Whisper transcript using both this reference and the corresponding style instruction (Table~\ref{tab:emomap}).

\paragraph{\textbf{T15} -- ZZZ} 
It first uses \texttt{emotion2vec\_base}\footnote{\url{https://huggingface.co/emotion2vec/emotion2vec_base}} to classify each utterance as neutral or non-neutral. 
Neutral utterances take an ASR+TTS path: Whisper medium.en\footnote{\url{https://huggingface.co/openai/whisper-medium.en}} transcribes the speech and VITS~\cite{kim2021conditional} re-synthesizes it with a single predefined target speaker. 
Non-neutral utterances are handled differently by the two submitted systems. The first (T15-1) uses UUVC copy-synthesis~\cite{chen2023unified}: the speech is split into content, prosody and speaker parts and rebuilt with the original speaker embedding, without explicitly replacing the source identity. The second (T15-2) leaves them unchanged, with no anonymization at all.

 \paragraph{\textbf{T18} -- RocknRiver} 
This system fine-tunes the \textbf{BM3} framework with emotion, privacy and linguistic objectives. It replaces the generated speaker vector with a fixed reference embedding and normalizes predicted pitch and duration for neutral utterances; non-neutral utterances retain the predicted prosody. A learned emotion embedding conditions IMS Toucan. The privacy loss uses a frozen ASV trained on \textbf{BM3}-anonymized data, while the linguistic loss compares frozen Whisper representations. Training uses \textit{EmoDB}, \textit{CREMA-D}, \textit{RAVDESS} and synthetic emotional speech from CosyVoice2.

\paragraph{\textbf{T24} -- Caramelo}
The system selects a pseudo-speaker by comparing the source emotion2vec embedding with an emotional reference bank built from \textit{MSP-Podcast}, English \textit{CAMEO} and \textit{MEAD}, then sampling uniformly among the 50 closest entries. Synthesis is routed by predicted emotion: Qwen3-TTS voice cloning for neutral and angry, VoxCPM2 voice cloning for \emph{sad}, and VoxCPM2 voice design for \emph{happy}. The routing is selected using development-set emotion accuracy. Voice-design prompts randomize target-voice attributes while retaining an emotion instruction; Table~\ref{tab:emomap} gives the style mapping.

\paragraph{\textbf{T32}\noncomp{} -- Chameleos}
It combines an ASR + SER + TTS pipeline with a signal-processing-based anonymization method. Whisper large-v3 transcribes the utterance and \texttt{emotion2vec\_plus\_large} predicts the emotion, whose top label is mapped to one of four classes (\emph{angry}, \emph{happy}, \emph{neutral}, \emph{sad}).
(i) Stage~1 (resynthesis): CosyVoice2 re-synthesizes the transcript using one \emph{fixed} setting per predicted class, using fixed prompts from a single \textit{IEMOCAP} speaker (the session-2 male actor). The \emph{happy}, \emph{neutral} and \emph{sad} classes use the voice cloning mode, each conditioned on a fixed reference waveform and its transcript. The angry class uses the instruction-controlled path with a fixed natural-language style instruction (``speak in a clearly angry voice, with tense energy, sharp emphasis, and a forceful pace'').
(ii) Stage~2 (McAdams): the synthesized waveform is post-processed by a mild McAdams transformation of the LPC spectral envelope (20 coefficients, coefficient sampled in $[0.75,0.95]$, 20~ms window, 10~ms shift), which warps formant-like structure to perturb residual vocal-tract cues.
\hl{The system uses \textit{IEMOCAP}, which is the emotion evaluation data and not among the permitted resources.} The scores reported here are the organizers' reproduced evaluation results.

\paragraph{\textbf{T37} -- SHIVA}
The system conditions synthesis on the transcript and a natural-language emotion instruction, without reference audio or a source-speaker embedding. The Track~1 submission follows three steps. (i)~{ASR}: Whisper large-v3 transcribes the utterances. (ii)~{Emotion detection}: \texttt{emotion2vec\_base} classifies the utterance into one of seven emotions (\emph{angry}, \emph{disgusted}, \emph{fearful}, \emph{happy}, \emph{neutral}, \emph{sad}, \emph{surprised}), and the label is mapped to a fixed instruction phrase of the form ``speaking with [emotion], [adjective] and [adjective] tone'', one per emotion (Table~\ref{tab:emomap}). The instruction specifies the detected emotion but does not include a target-voice description. (iii)~{TTS}: Qwen3-TTS voice design mode synthesizes the anonymized speech from the transcript and this instruction.

\subsubsection{Disentanglement VC}

\paragraph{\textbf{T1} -- Xihua}
This inference-time extension keeps the frozen \textbf{B5} backbone and modifies its speaker, pitch and content conditioning. For each utterance, it samples 100 target candidates, combines the three farthest speaker vectors with distance-based weights and adds Gaussian perturbation. Pitch mean reversion depends on an annotation-free vowel-likeness score, while the quantized content representation receives mild normalization, noise and smoothing. Three prosodic candidates are compared using speaker distance, content similarity and emotion-related proxies with a signal-quality penalty.

\paragraph{\textbf{T2}\noncomp{} -- PSST1}
The system replaces the OHNN speaker anonymizer of SSL-SAS~\cite{miao2022language} with a flow-matching generator over ECAPA-TDNN embeddings. The source embedding is mapped to a latent representation, blended with random noise and decoded. An emotion-conditioned variant uses automatically generated training labels, followed by an emotion-compensation module trained on \textit{MSP-IMPROV} and \textit{ESD}. \hl{The training pseudo-labels were generated with an IEMOCAP-fine-tuned SER model; IEMOCAP is outside the permitted training resources, making the submission noncompliant.}

\paragraph{\textbf{T12} -- M-PSIvacy}
In this system a frozen wav2vec2 encoder extracts content embeddings from the input speech, which are upsampled and quantized by a single-codebook factorized VQ, aiming to discard whatever is not needed to reproduce the content embedding. A bi-GRU followed by a fully retrained HiFi-GAN generator then maps the quantized representation back to a waveform. The submitted system is trained with a single loss aligning the input and output content embeddings (MSE + cosine). There is no reconstruction loss, so nothing requires the output to resemble the input acoustically, and no speaker embedding or pseudo-speaker is used. A second variant adds an adversarial branch in which a speaker classifier is trained with a Binary Cross Entropy (BCE) loss on speaker labels and connected through gradient reversal, so that the bottleneck is explicitly pushed to discard speaker information. This variant was not used for the submission, as the adversarial objective severely degraded intelligibility.
 
 \paragraph{\textbf{T13} -- SpeechTek}
The utterance is split into content, speaker, and emotion/pitch, and a HiFi-GAN generator resynthesizes the waveform, with anonymization applied only to the speaker branch. The feature extractors are frozen: a Whisper large-v3-turbo\footnote{\url{https://huggingface.co/openai/whisper-large-v3-turbo}} encoder followed by a linear content projector (MEUSLI~\cite{meusli}) for content, an ECAPA pool swap over \textit{VoxCeleb1} for the speaker, and emotion2vec and CREPE for emotion and pitch. The generator is conditioned on the speaker embedding through dual AdaIN~\cite{adain}. On top of this, the HiFi-GAN generator is fine-tuned with an added speaker-adversarial term. Besides the usual reconstruction and GAN losses, it also minimizes the cosine similarity between the ECAPA embedding of its output and that of the source speaker, which pushes the synthesized voice away from the source in verifier space. The ECAPA verifier is frozen, so gradients flow through it only to update the generator.

 \subsubsection{Generative VC}

\paragraph{\textbf{T23\textsuperscript{\ensuremath{\dagger}}}}
A frozen Seed-VC~v2 generates content tokens under a randomly sampled \textit{LibriTTS train-other-500} target context. During flow matching, source-conditioning-aware projected classifier-free guidance removes the component of token guidance aligned with the source acoustic prompt, using a projection smoothed over 21 frames. The method requires no additional training.

\subsection{Description of systems in Track~2}
\label{ssec:track2_systems}

Most Track~2 submissions are transferred from Track~1. Five teams (\textbf{T3}, \textbf{T7}, \textbf{T18}, \textbf{T24}, \textbf{T37}) submitted ASR + TTS cascades to both tracks, in most cases reusing the same backbone and adapting only the reference material or the prompt to the multilingual setting. In the disentanglement-VC family, \textbf{T13} submitted to both tracks while \textbf{T11} submitted to Track~2 only. The \textbf{T23\textsuperscript{\ensuremath{\dagger}}} generative-VC system was transferred without additional training.

\subsubsection{ASR + TTS cascades}

\paragraph{\textbf{T3} -- Voicecode}
The Track~2 configuration shares the voice-design backbone but removes the emotion front-end entirely. Instead, three language-aware prompt profiles (concise, news-register, and dictation-oriented with phonological-fidelity constraints) each generate a candidate for non-English input, and the transcript-faithfulness gate selects the output, with a conservative fallback to the standard path.

\paragraph{\textbf{T7} -- AISRC}
The Track~1 cascade is transferred with one change: the emotion prompt bank is rebuilt from \textit{CAMEO}~\cite{cameo}, a multilingual emotional speech collection, so that the reference language matches the source language.

\paragraph{\textbf{T18} -- RocknRiver}
The same fine-tuned \textbf{BM3} framework is applied to all four languages without architectural change. The two submissions differ in how the target speaker is chosen and how prosody is handled. \textbf{T18-1} uses a single fixed multilingual reference and normalizes prosody only for neutral utterances. \textbf{T18-2}\noncomp{} instead draws references from a pool of 921 embeddings, one per speaker of \textit{train-clean-360}, and assigns them by farthest-point sampling: each time a reference is chosen, the original embedding of that utterance is stored, and for every later utterance the system compares its embedding against all stored ones, so that two utterances with similar embeddings do not receive the same reference. \hl{The assignment for one utterance therefore depends on the utterances processed before it, which does not meet the requirement that a pseudo-speaker be assigned to each utterance independently of any other utterance.}

\paragraph{\textbf{T24} -- Caramelo}
For Track~2, the selected backbone is VoxCPM2 with top-50 emotion-similarity retrieval. The reference audio is now chosen by language. English keeps the Track~1 bank, while French, Spanish and German each use the matching \textit{CAMEO}~\cite{cameo} subset, so the reference is always in the same language as the input. The authors found that a reference in a different language makes the model invent words or switch into the reference language.

\paragraph{\textbf{T37} -- SHIVA}
Two instruction modes are submitted, differing only in whether emotion is used to build the instruction. The first mode (\textbf{T37-1}) uses a voice-description pool: 100 English voice descriptions are written in advance from a six-attribute template (age, gender, pitch, characteristic, pace, role), balanced across attribute values, and one of them is drawn at random for each utterance. The instruction therefore describes only the target voice, with no reference to the source emotion. The second mode (\textbf{T37-2}) instead reuses the Track~1 instruction, in which the predicted emotion is mapped to a fixed style phrase, so the instruction describes the emotion rather than the voice. In both modes, the TTS backbone is conditioned on the transcript and the selected instruction.

\subsubsection{Disentanglement VC}

\paragraph{\textbf{T11} -- AI4AI}
It enhances \textbf{BM1} with two utterance-level mechanisms: a log-domain F0 Z-score transform that remaps the absolute pitch range to predefined gender-target statistics while preserving the relative contour, and a temperature-scaled weighted pooling over the cosine-farthest speaker candidates with cluster-scaled Gaussian perturbation, intended to make the target mapping less predictable. 

\paragraph{\textbf{T13} -- SpeechTek}
The Track~1 pipeline is kept, but the content branch is changed. In Track~1 the content is a continuous representation from the Whisper encoder. The authors report that its multilingual counterpart carried source timbre through to the output, so here the content is instead encoded as \emph{discrete} units, obtained by clustering mHuBERT-147\footnote{\url{https://huggingface.co/utter-project/mHuBERT-147}} features with multilingual $k$-means into $K{=}1000$ clusters. The discrete bottleneck is intended to reduce source-speaker information in the content branch and give the target-speaker embedding greater control over the synthesized voice. The multilingual HiFi-GAN generator is retrained on a balanced \textit{VoxPopuli} mixture.

 \subsubsection{Generative VC}
\paragraph{\textbf{T23\textsuperscript{\ensuremath{\dagger}}}}
The Track~1 configuration is transferred to all four languages with no re-tuning: the same frozen Seed-VC~v2 backbone, the same random-target conditioning with the target utterance sampled from \textit{train-other-500}, and the same guidance weights ($\lambda_s{=}1.2$, $\lambda_c{=}2.9$). No multilingual component is added, so the reference pool remains English even for non-English input, and the method is training-free in both tracks.

\subsection{Detailed evaluation scores}
\label{app:scores}

Tables~\ref{tab:results_track1} and~\ref{tab:results_track2} list the
reproduced evaluation-set scores underlying the scatter plots of
Section~\ref{sec:results}. Grey columns in Table~\ref{tab:results_track2}
contain the ranking scores: language-averaged EER and WER, and UAR computed over emotion classes on the pooled multilingual set.

\begin{table}[!t]
\centering
\caption{Track~1 results on the evaluation (test) set, reproduced by the
organizers after receiving each team's anonymized data; baseline and
original-speech figures are the organizers' official runs. Reported
metrics are \eer{} (\%), WER (\%) and UAR (\%). Anonymized-speech EER uses the semi-informed attacker; 
Systems are grouped by family and, within each
family, listed by increasing team ID.
Color coding and the noncompliance marker follow
Table~II. Same scores as Figure~2.}
\label{tab:results_track1}
\footnotesize
\setlength{\tabcolsep}{6.0pt}
\begin{tabular}{@{}l l r r r@{}}
\toprule
\textbf{ID} & \textbf{System} & \textbf{\eer{}} $\uparrow$ &
\textbf{WER} $\downarrow$ & \textbf{UAR} $\uparrow$ \\
\midrule
-- & Original & 3.41 & 1.84 & 71.06 \\
\cellcolor{Gray!5}B2 & McAdams & 3.72 & 9.11 & 53.52 \\
\cellcolor{Orange!20}B3 & STTTS & 14.24 & 4.26 & 37.70 \\
\cellcolor{Orange!20}B4 & NAC & 11.13 & 5.90 & 42.78 \\
\cellcolor{Orange!20}B5 & ASR-BN & 17.05 & 4.53 & 38.09 \\
\midrule
\multicolumn{5}{@{}l}{\textit{(1) ASR + TTS cascades}} \\
\cellcolor{Emerald!70}T3 & \texttt{voxcpm2\_vd} & 43.43 & 1.29 & 59.35 \\
\cellcolor{Emerald!30}T7 & \texttt{emotts} & 31.08 & 3.24 & 55.78 \\
\cellcolor{Emerald!30}T15-1 & \texttt{ours\_1} & 32.02 & 3.79 & 56.18 \\
\cellcolor{Emerald!30}T15-2 & \texttt{ours\_2} & 31.39 & 3.72 & 64.69 \\
\cellcolor{Emerald!30}T18 & \texttt{feats8} & 32.42 & 6.58 & 31.81 \\
\cellcolor{Emerald!30}T24 & \texttt{ensemble2} & 36.11 & 4.01 & 42.71 \\
\cellcolor{Emerald!30}T32\noncomp{} & \texttt{cosyemotion\_v2} & 32.70 & 4.29 & 65.94 \\
\cellcolor{Emerald!30}T37 & \texttt{VD-E2V-T1} & 31.60 & 2.45 & 42.42 \\
\midrule
\multicolumn{5}{@{}l}{\textit{(2) Disentanglement VC}} \\
\cellcolor{Orange!20}T1 & \texttt{FAR\_CAP\_DSF} & 17.35 & 5.75 & 36.89 \\
\cellcolor{Gray!5}T2\noncomp{} & \texttt{flow\_303} & 2.53 & 2.43 & 58.39 \\
\cellcolor{Gray!5}T12 & \texttt{cb65536} & 8.92 & 2.59 & 43.20 \\
\cellcolor{Gray!5}T13 & \texttt{adv\_ep170} & 8.73 & 2.51 & 38.60 \\
\midrule
\multicolumn{5}{@{}l}{\textit{(3) Generative VC}} \\
\cellcolor{Orange!20}T23\textsuperscript{\ensuremath{\dagger}} & \texttt{smooth21} & 19.46 & 4.30 & 40.18 \\
\bottomrule
\end{tabular}
\end{table}

\begin{table*}[!t]
\centering
\caption{Track~2 results on the evaluation (test) set, reproduced by the
organizers after receiving each team's anonymized data; baseline and
original-speech figures are the organizers' official runs. Reported
metrics are \eer{} (\%) and WER (\%) per language and on
average (semi-informed EER for anonymized speech),
and recall (\%) per emotion class after pooling all four languages in \textit{EmoTrack2}. UAR (\%) is the unweighted mean of these four class recalls. Grey columns
are the values used for ranking: \eer{} and WER averaged over languages,
and UAR computed on the pooled multilingual emotion set. Systems are grouped by family
and, within each family, listed by increasing team ID.
Color coding and the noncompliance marker follow
Table~II. Same scores as Figure~3.}
\label{tab:results_track2}
\scriptsize
\setlength{\tabcolsep}{2.2pt}
\begin{tabular}{@{}l l rrrr >{\columncolor{gray!18}}c rrrr >{\columncolor{gray!18}}c rrrr >{\columncolor{gray!18}}c@{}}
\toprule
& & \multicolumn{4}{c}{\textbf{\eer{} per language} $\uparrow$} &
\textbf{\eer{} avg} $\uparrow$ &
\multicolumn{4}{c}{\textbf{WER per language} $\downarrow$} &
\textbf{WER avg} $\downarrow$ &
\multicolumn{4}{c}{\textbf{Recall per emotion} $\uparrow$} &
\textbf{UAR} $\uparrow$ \\
\cmidrule(lr){3-6}\cmidrule(lr){8-11}\cmidrule(lr){13-16}
\textbf{ID} & \textbf{System} & en & de & es & fr & & en & de & es & fr & & sad & ang & hap & neu & \\
\midrule
-- & Original & 4.21 & 3.28 & 3.03 & 6.48 & 4.25 & 5.46 & 5.39 & 3.75 & 5.13 & 4.93 & 73.50 & 83.40 & 68.08 & 90.64 & 78.90 \\
\cellcolor{Gray!5}BM1 & SSL HuBERT & 3.40 & 1.36 & 1.58 & 2.08 & 2.10 & 8.55 & 9.50 & 6.20 & 9.90 & 8.53 & 47.86 & 12.83 & 39.62 & 70.21 & 42.63 \\
\cellcolor{Orange!20}BM2 & Phone+GAN, prosody & 7.53 & 10.90 & 8.74 & 15.30 & 10.62 & 15.41 & 24.40 & 28.92 & 42.24 & 27.74 & 25.64 & 24.15 & 20.00 & 46.38 & 29.04 \\
\cellcolor{Emerald!30}BM3 & Phone+GAN, no prosody & 20.40 & 46.05 & 45.92 & 46.25 & 39.65 & 7.73 & 10.10 & 10.12 & 11.99 & 9.98 & 10.68 & 5.66 & 11.54 & 71.49 & 24.84 \\
\midrule
\multicolumn{17}{@{}l}{\textit{(1) ASR + TTS cascades}} \\
\cellcolor{Emerald!30}T3 & \texttt{voxcpm2\_vd} & 17.67 & 36.03 & 34.95 & 35.93 & 31.15 & 4.51 & 12.40 & 10.79 & 14.74 & 10.61 & 22.65 & 62.26 & 28.85 & 52.34 & 41.53 \\
\cellcolor{Emerald!30}T7 & \texttt{emotts} & 26.39 & 37.61 & 39.96 & 40.51 & 36.12 & 7.65 & 11.56 & 7.41 & 10.91 & 9.38 & 64.10 & 80.00 & 39.23 & 65.53 & 62.22 \\
\cellcolor{Emerald!70}T18-1 & \texttt{final\_6} & 32.60 & 47.09 & 46.01 & 47.81 & 43.38 & 8.84 & 8.92 & 9.26 & 13.33 & 10.09 & 30.77 & 36.23 & 31.54 & 56.17 & 38.68 \\
\cellcolor{Emerald!70}T18-2\noncomp{} & \texttt{final\_3} & 24.29 & 43.64 & 46.41 & 47.91 & 40.56 & 13.41 & 16.40 & 15.44 & 17.43 & 15.67 & 23.08 & 44.15 & 38.46 & 30.64 & 34.08 \\
\cellcolor{Emerald!70}T24 & \texttt{voxcpm2\_top50} & 44.81 & 42.35 & 43.87 & 44.55 & 43.90 & 7.27 & 10.75 & 5.38 & 8.00 & 7.85 & 49.15 & 55.85 & 44.62 & 75.75 & 56.34 \\
\cellcolor{Emerald!70}T37-1 & \texttt{VD-Pool-T2} & 28.02 & 45.31 & 44.07 & 46.06 & 40.86 & 6.30 & 6.33 & 5.17 & 7.33 & 6.28 & 10.26 & 15.85 & 23.46 & 58.30 & 26.97 \\
\cellcolor{Emerald!30}T37-2 & \texttt{VD-E2V-T2} & 27.42 & 41.41 & 40.90 & 41.23 & 37.74 & 6.30 & 7.45 & 5.48 & 7.92 & 6.79 & 25.64 & 61.13 & 60.39 & 67.23 & 53.60 \\
\midrule
\multicolumn{17}{@{}l}{\textit{(2) Disentanglement VC}} \\
\cellcolor{Gray!5}T11 & F0-Zscore + pool & 4.74 & 5.79 & 6.20 & 7.84 & 6.14 & 11.87 & 13.45 & 8.99 & 14.98 & 12.32 & 18.38 & 40.38 & 20.39 & 39.15 & 29.57 \\
\cellcolor{Gray!5}T13 & \texttt{unit\_ml} & 3.64 & 2.37 & 1.94 & 2.63 & 2.64 & 9.68 & 9.22 & 5.49 & 8.70 & 8.27 & 31.20 & 73.96 & 29.23 & 43.83 & 44.56 \\
\midrule
\multicolumn{17}{@{}l}{\textit{(3) Generative VC}} \\
\cellcolor{Gray!5}T23\textsuperscript{\ensuremath{\dagger}} & \texttt{global} & 7.88 & 10.21 & 7.50 & 9.93 & 8.88 & 12.08 & 18.57 & 12.54 & 18.66 & 15.46 & 6.41 & 7.93 & 13.85 & 78.30 & 26.62 \\
\bottomrule
\end{tabular}
\end{table*}

\begin{table}[!t]
\centering
\caption{Soft emotion-preservation metrics between paired original and
anonymized evaluation utterances, computed with the official SER models
(Track~1: wav2vec2 fine-tuned on \textit{IEMOCAP}; Track~2:
\texttt{emotion2vec\_plus\_large}).
Arrows give the direction of better
preservation. The last row of each block is the Spearman correlation
$\rho$ with the official UAR, computed from unrounded scores (all $p<0.01$).}
\label{tab:soft_emotion}
\footnotesize
\setlength{\tabcolsep}{4.5pt}
\begin{tabular}{@{}l r r r r r@{}}
\toprule
\textbf{ID} & \textbf{MED} $\downarrow$ & \textbf{MCS} $\uparrow$ &
\textbf{MKLD} $\downarrow$ & \textbf{UAR\textsubscript{pred}} $\uparrow$ &
\textbf{UAR} $\uparrow$ \\
\midrule
\multicolumn{6}{@{}l}{\textit{Track~1}} \\
T3    & 0.69 & 0.52 & 5.54 & 51.2 & 59.35 \\
T7    & 0.67 & 0.53 & 5.85 & 50.5 & 55.78 \\
T15-1 & 0.58 & 0.60 & 4.14 & 59.6 & 56.18 \\
T15-2 & 0.28 & 0.81 & 1.93 & 81.7 & 64.69 \\
T18   & 1.01 & 0.29 & 7.66 & 27.3 & 31.81 \\
T24   & 0.81 & 0.44 & 6.60 & 42.9 & 42.71 \\
T32\noncomp{} & 0.57 & 0.61 & 5.36 & 58.1 & 65.94 \\
T37   & 0.88 & 0.38 & 7.11 & 37.7 & 42.42 \\
T1    & 0.83 & 0.42 & 6.64 & 38.3 & 36.89 \\
T2\noncomp{}  & 0.56 & 0.61 & 4.25 & 59.2 & 58.39 \\
T12   & 0.74 & 0.49 & 5.69 & 44.8 & 43.20 \\
T13   & 0.86 & 0.41 & 4.32 & 36.7 & 38.60 \\
T23\textsuperscript{\ensuremath{\dagger}}   & 0.83 & 0.42 & 6.70 & 40.4 & 40.18 \\
\addlinespace[1pt]
$\rho$ vs.\ UAR & $-0.90$ & $+0.90$ & $-0.71$ & $+0.91$ & -- \\
\midrule
\multicolumn{6}{@{}l}{\textit{Track~2}} \\
T3     & 0.87 & 0.38 & 6.07 & 38.1 & 41.53 \\
T7     & 0.55 & 0.63 & 3.39 & 71.3 & 62.22 \\
T18-1  & 0.97 & 0.30 & 5.98 & 36.7 & 38.68 \\
T18-2\noncomp{} & 1.03 & 0.25 & 6.68 & 32.0 & 34.08 \\
T24    & 0.57 & 0.60 & 3.45 & 60.3 & 56.34 \\
T37-1  & 1.02 & 0.27 & 7.78 & 27.5 & 26.97 \\
T37-2  & 0.59 & 0.61 & 3.57 & 63.1 & 53.60 \\
T11    & 0.98 & 0.29 & 4.86 & 29.5 & 29.57 \\
T13    & 0.74 & 0.49 & 3.28 & 46.5 & 44.56 \\
T23\textsuperscript{\ensuremath{\dagger}}    & 1.03 & 0.26 & 6.91 & 25.4 & 26.62 \\
\addlinespace[1pt]
$\rho$ vs.\ UAR & $-0.93$ & $+0.92$ & $-0.83$ & $+0.99$ & -- \\
\bottomrule
\end{tabular}
\end{table}

\begin{table}[!t]
\centering
\caption{Effect of SSTC pretraining on Track~1 semi-informed test EER~(\%). Both attackers are fine-tuned on each system's anonymized training data. $\Delta$ is EER with SSTC minus EER without SSTC, in percentage points; negative values indicate a stronger attack.} 
\label{tab:results_track1_pretraining}
\footnotesize
\setlength{\tabcolsep}{5pt}
\begin{tabular}{@{}lrrr@{}}
\toprule
\textbf{System} & \textbf{\shortstack{Without\\SSTC}} & \textbf{\shortstack{With SSTC\\(official)}} & $\boldsymbol{\Delta}$ \\
\midrule
\multicolumn{4}{@{}l}{\textit{Baselines}} \\
B2 & 4.82 & 3.72 & $-1.10$ \\
B3 & 15.45 & 14.24 & $-1.21$ \\
B4 & 12.66 & 11.13 & $-1.53$ \\
B5 & 18.36 & 17.05 & $-1.31$ \\
\midrule
\multicolumn{4}{@{}l}{\textit{ASR + TTS cascades}} \\
T3 & 45.04 & 43.43 & $-1.61$ \\
T7 & 42.45 & 31.08 & $-11.37$ \\
T15-1 & 32.90 & 32.02 & $-0.88$ \\
T15-2 & 31.08 & 31.39 & $+0.31$ \\
T18 & 34.39 & 32.42 & $-1.97$ \\
T24 & 44.34 & 36.11 & $-8.23$ \\
T32\noncomp{} & 42.63 & 32.70 & $-9.93$ \\
T37 & 33.00 & 31.60 & $-1.40$ \\
\midrule
\multicolumn{4}{@{}l}{\textit{Disentanglement VC}} \\
T1 & 18.35 & 17.35 & $-1.00$ \\
T2\noncomp{} & 3.33 & 2.53 & $-0.80$ \\
T12 & 10.62 & 8.92 & $-1.70$ \\
T13 & 10.33 & 8.73 & $-1.60$ \\
\midrule
\multicolumn{4}{@{}l}{\textit{Generative VC}} \\
T23\textsuperscript{\ensuremath{\dagger}} & 20.26 & 19.46 & $-0.80$ \\
\bottomrule
\end{tabular}
\end{table}

\subsection{Additional emotion-preservation metrics}
\label{app:emotion_metrics}
Table~\ref{tab:soft_emotion} compares paired original and anonymized utterances using the official SER models. MED and MCS are the mean Euclidean distance and mean cosine similarity between the two utterances' emotion embeddings. MKLD is the mean KL divergence between their predicted emotion-class posterior distributions. These measures are averaged over paired evaluation utterances; lower MED and MKLD and higher MCS indicate better preservation. UAR\textsubscript{pred} is the unweighted average recall of emotion classes predicted on anonymized speech, using the labels predicted on original speech as the reference, following~\cite{nguyen26b_odyssey}. Official \uar{} instead uses the evaluation corpus's reference emotion labels.

The final row of each track reports Spearman correlation with official \uar{}. MED and MCS reach absolute correlations of 0.90 on Track~1 and 0.92--0.93 on Track~2; MKLD reaches 0.71 and 0.83, respectively. MKLD therefore remains associated with \uar{}, but yields less consistent system ordering than MED and MCS. Unlike \uar{}, MKLD is sensitive to changes in the full posterior distribution even when the predicted class is unchanged; it also takes the original SER output as its reference, which need not agree with the corpus label. These distinctions can produce different rankings, but the correlations do not identify the cause of the observed differences. The reported $p$-values test association with \uar{}, not whether the correlations differ significantly from one another. All these measures use the same SER models as the official evaluation and provide complementary model-based checks, without establishing which metric better reflects listeners' judgments.

\subsection{Effect of SSTC pretraining}
\label{app:sstc_pretraining}

As a supplementary check of the attacker configuration, we compare the WavLM--ECAPA attackers with and without SSTC pretraining on Track~1. The two conditions use the same WavLM--ECAPA architecture and identical subsequent fine-tuning settings. In the condition without SSTC pretraining, ECAPA-TDNN is randomly initialized before fine-tuning. For each anonymization system, both attackers are fine-tuned on the same anonymized training data and evaluated on the same official mixed-gender test trials; the comparison varies whether the SSTC pretraining stage is included. Table~\ref{tab:results_track1_pretraining} reports the resulting semi-informed \eer{}s; the SSTC-pretrained condition is the evaluation attacker.

SSTC pretraining lowers \eer{} for 16 of the 17 evaluated anonymization systems, including all four baselines and seven of the eight cascades. The largest cascade reductions are observed for \textbf{T7} (42.45\% to 31.08\%, 11.37 percentage points), \textbf{T32}\noncomp{} (42.63\% to 32.70\%, 9.93 points) and \textbf{T24} (44.34\% to 36.11\%, 8.23 points). The reduction for \textbf{T3} is smaller (45.04\% to 43.43\%, 1.61 points). \textbf{T15-2} is the only exception, with a 0.31-point increase. The effect therefore varies substantially across systems.

These differences affect the privacy categories: \textbf{T7} and \textbf{T24} meet the 40\% threshold without SSTC pretraining but fall into the 30\% category under the attacker. Among disentanglement systems, \textbf{T12} and \textbf{T13} fall below the 10\% threshold. These results support the chosen attacker configuration across several ASR+TTS cascades. They do not establish a uniform benefit or identify which residual cues account for the stronger attack.

\subsection{Transcript-based attacker model}
\label{app:attacker_transcript}

For the transcript-based attacker model described in Section~\ref{ssec:attacker_types}, training was performed using the transcripts of the \textit{LibriSpeech train-clean-360} dataset for Track~1 and those of the corresponding language-specific \textit{MLS} training
partition for Track~2. 

Each transcript is processed using a frozen BGE-M3~\cite{bge-m3}\footnote{\url{https://huggingface.co/BAAI/bge-m3}} multilingual text-embedding model built using the
XLM-RoBERTa-large Transformer encoder.\footnote{\url{https://huggingface.co/docs/transformers/model_doc/xlm-roberta}}
Mean-pooled representations are passed through a trainable projection network with successive output dimensions of 512 and 256, followed by a corpus-specific speaker-classification
head.
The classification head has one output per speaker in the corresponding training partition.
The projection network and classification head are jointly optimized using additive angular margin softmax (AAM-softmax) loss.

\subsection{Attacker training loss as a diagnostic}
\label{app:loss}
\begin{figure}[t]
  \centering
  \paperfigure[width=0.49\textwidth]{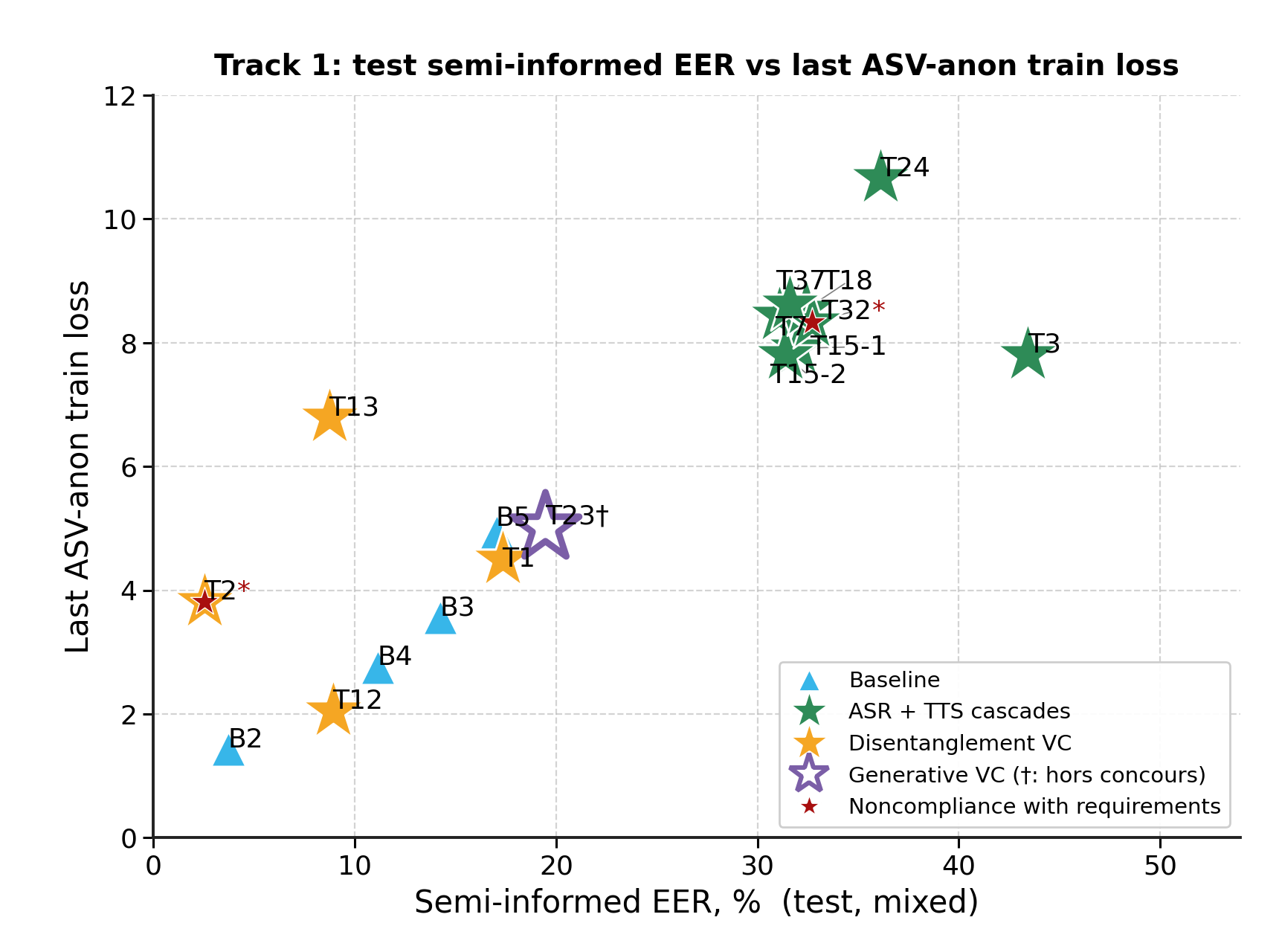}\hfill
  \paperfigure[width=0.49\textwidth]{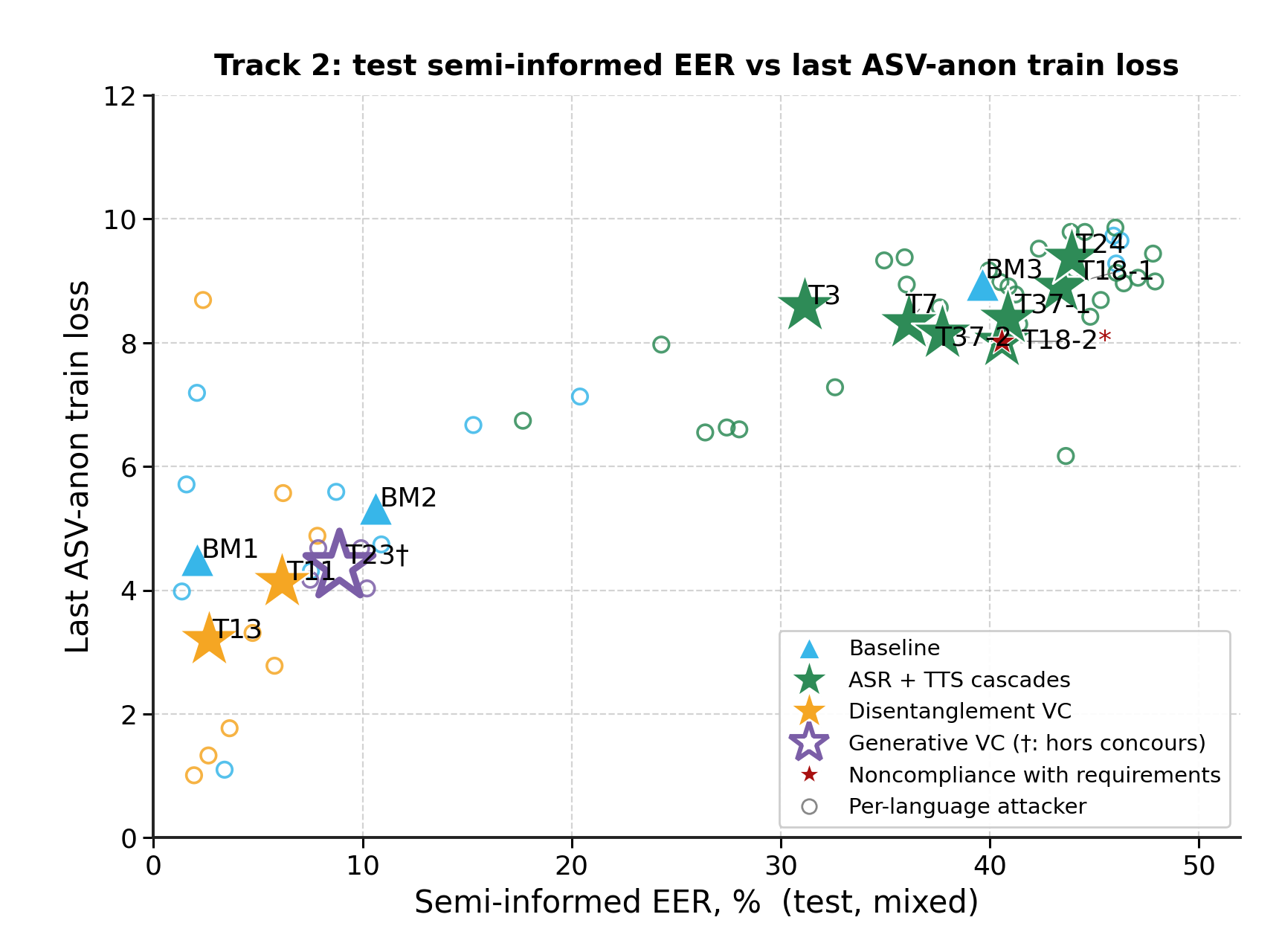}
  \caption{Test semi-informed \eer{} vs.\ the final training loss of the
  corresponding fine-tuned semi-informed attacker, for Track~1 (top) and
  Track~2 (bottom). For Track~2, the stars mark the four-language averages
  and the small circles the individual language-specific attackers.}
  \label{fig:eer_vs_loss}
\end{figure}

Panariello et al.~\cite{panariello2025risks} showed that semi-informed \eer{}s can overestimate privacy protection when the ASV attacker is mismatched to, or ineffectively trained using anonymized data.
They proposed comparing validation and evaluation \eer{}s as a means to detect privacy overestimates. Accordingly, we examine the relationship between the attacker's final training loss and test \eer{}s.\footnote{We report training loss because training and development losses showed consistent trends in our experiments.}

Figure~\ref{fig:eer_vs_loss} compares each attacker's final
training loss with its test \eer{}. A low training loss combined with a high test \eer{} would warrant checking whether the learned cues generalize to the evaluation data.
This pattern is not prominent in the observed results. 
Instead, higher test \eer{} generally accompanies higher training loss, suggesting no obvious discrepancy between training and evaluation performance.

Disentanglement and generative VC systems generally yield lower training losses (roughly 2--7) and lower \eer{}s, whereas ASR+TTS systems yield higher losses (roughly 8--11) and higher \eer{}s.
For ASR+TTS systems, the higher training loss indicates difficulty learning to distinguish speakers in the anonymized training data.
This may reflect reduced speaker information, limitations
in attacker training data, model capacity or optimization,
or a combination of these factors.

Training loss alone therefore cannot establish whether privacy is overestimated. It provides a useful diagnostic alongside validation and test performance, but does not by itself establish whether the semi-informed attackers were adequately trained.

\end{document}